\PassOptionsToPackage{dvipsnames}{xcolor}
\documentclass[aps,prx,reprint,superscriptaddress,nofootinbib,longbibliography,floatfix]{revtex4-2}
\usepackage[T1]{fontenc}
\usepackage{amsmath,amssymb,amsthm,mathtools,bm,graphicx,booktabs,array}
\usepackage{tikz,enumitem,microtype}
\usetikzlibrary{calc,arrows.meta,decorations.pathreplacing,decorations.markings,positioning,fit,backgrounds,patterns.meta}

\definecolor{Gray}{gray}{0.5}

\usepackage[dvipsnames]{xcolor}
\usepackage{graphicx}
\usepackage{float}
\usepackage{newtxtext,newtxmath}
\usepackage[colorlinks=true,linkcolor=Blue,citecolor=Blue,urlcolor=Blue]{hyperref}

\newcommand{\Z}{\mathbb Z}
\newcommand{\C}{\mathbb C}
\newcommand{\I}{\mathbb I}

\newcommand{\sX}{\mathsf X}\newcommand{\sZ}{\mathsf Z}\newcommand{\sY}{\mathsf Y}
\newcommand{\sQ}{\mathsf Q}\newcommand{\sF}{\mathsf F}

\newcommand{\sS}{\mathsf S}
\newcommand{\sv}{\mathsf v}\newcommand{\sV}{\mathsf V}

\newcommand{\SM}{Supplemental Material}

\theoremstyle{definition}
\theoremstyle{remark}
\graphicspath{{figures/}}
\definecolor{xlink}{HTML}{D1453B}
\definecolor{ylink}{HTML}{2F6FB3}
\definecolor{zlink}{HTML}{E0A21A}
\definecolor{walls}{HTML}{2A78D6}
\definecolor{hzero}{HTML}{FFFFFF}
\definecolor{hone}{HTML}{CDE2FB}
\definecolor{htwo}{HTML}{86B6EF}
\tikzset{
  dia/.style={baseline=(current bounding box.center),line cap=round,line join=round},
  tA/.style={circle,draw=black,fill=white,line width=0.6pt,minimum size=8pt,inner sep=0pt},
  tB/.style={circle,draw=black,fill=black!85,line width=0.6pt,minimum size=8pt,inner sep=0pt},
  xl/.style={draw=xlink,line width=1.1pt},
  yl/.style={draw=ylink,line width=1.1pt},
  zl/.style={draw=zlink,line width=1.1pt},
  ph/.style={draw=black,line width=0.7pt},
  op/.style={rectangle,draw=black,fill=white,line width=0.5pt,minimum size=7.5pt,inner sep=0.6pt,font=\scriptsize},
  mpo/.style={draw=black!55,line width=0.6pt},
  seed/.style={circle,draw=black,fill=black!20,line width=0.5pt,minimum size=5.5pt,inner sep=0pt},
  lab/.style={font=\scriptsize,inner sep=1pt},
  blk/.style={rectangle,draw=black,fill=white,line width=0.5pt,minimum width=19pt,minimum height=12pt,inner sep=1pt,font=\scriptsize},
  cut/.style={draw=zlink,line width=1.8pt},
  fl/.style={decoration={markings,mark=at position 0.62 with {\arrow{Stealth[length=4pt]}}},postaction={decorate}},
}
\newcommand{\Qtensor}[1][]{%
  \begin{tikzpicture}[dia,scale=0.42]
    \draw[zl] (0,0)--(1.15,0) node[lab,right]{$k$};
    \draw[xl] (0,0)--(120:1.15) node[lab,above left=-1pt]{$i$};
    \draw[yl] (0,0)--(240:1.15) node[lab,below left=-1pt]{$j$};
    \draw[ph] (0,0)--(0,1.05) node[lab,above]{$s$};
    \draw[ph] (0,0)--(0,-1.05) node[lab,below]{$s'$};
    \node[tA] at (0,0){};
  \end{tikzpicture}}
\newcommand{\Atensor}{%
  \begin{tikzpicture}[dia,scale=0.42]
    \draw[zl] (0,0)--(1.55,0) node[lab,right]{$k$};
    \draw[xl] (0,0)--(120:1.55) node[lab,above left=-1pt]{$i$};
    \draw[yl] (0,0)--(240:1.55) node[lab,below left=-1pt]{$j$};
    \draw[ph] (0,0)--(0,1.05) node[lab,above]{$s$};
    \draw[ph] (0,0)--(0,-0.85);
    \node[lab] at (.86,.32) {$z$};
    \node[lab] at (-.74,.60) {$x$};
    \node[lab] at (-.74,-.60) {$y$};
    \node[tA] at (0,0){};
    \node[seed] at (0,-0.95){};
    \node[lab,anchor=west] at (.28,-.95) {$|\phi\rangle$};
  \end{tikzpicture}}
\newcommand{\hexagon}[2]{%
  \draw[xl] ($(#1,#2)+(0:1)$)--($(#1,#2)+(60:1)$);
  \draw[zl] ($(#1,#2)+(60:1)$)--($(#1,#2)+(120:1)$);
  \draw[yl] ($(#1,#2)+(120:1)$)--($(#1,#2)+(180:1)$);
  \draw[xl] ($(#1,#2)+(180:1)$)--($(#1,#2)+(240:1)$);
  \draw[zl] ($(#1,#2)+(240:1)$)--($(#1,#2)+(300:1)$);
  \draw[yl] ($(#1,#2)+(300:1)$)--($(#1,#2)+(360:1)$);}
\newcommand{\hexsites}[2]{%
  \foreach \a in {0,120,240} {\node[tA,minimum size=5pt] at ($(#1,#2)+(\a:1)$){};}
  \foreach \a in {60,180,300} {\node[tB,minimum size=5pt] at ($(#1,#2)+(\a:1)$){};}}
\newcommand{\hexfill}[3]{\fill[#3] ($(#1,#2)+(0:1)$)--($(#1,#2)+(60:1)$)--($(#1,#2)+(120:1)$)--($(#1,#2)+(180:1)$)--($(#1,#2)+(240:1)$)--($(#1,#2)+(300:1)$)--cycle;}

\newcommand{\Qdressed}[5]{%
  \begin{tikzpicture}[dia,scale=0.42]
    \draw[zl] (0,0)--(2.0,0);
    \draw[xl] (0,0)--(120:2.0);
    \draw[yl] (0,0)--(240:2.0);
    \draw[ph] (0,0)--(0,1.5);
    \ifnum#5=1 \draw[ph] (0,0)--(0,-0.85); \else \draw[ph] (0,0)--(0,-1.3); \fi
    \node[tA] at (0,0){};
    \ifnum#5=1 \node[seed] at (0,-0.95){}; \fi
    \if\relax\detokenize{#1}\relax\else \node[op] at (1.25,0){$#1$}; \fi
    \if\relax\detokenize{#2}\relax\else \node[op] at (120:1.3){$#2$}; \fi
    \if\relax\detokenize{#3}\relax\else \node[op] at (240:1.3){$#3$}; \fi
    \if\relax\detokenize{#4}\relax\else \node[op] at (0,0.85){$#4$}; \fi
  \end{tikzpicture}}
\newcommand{\AEdiagram}{%
  \begin{tikzpicture}[dia,scale=0.42]
    \draw[zl] (0,0)--(1.75,0);
    \draw[xl] (0,0)--(120:1.75);
    \draw[yl] (0,0)--(240:1.75);
    \draw[ph] (0,0)--(0,1.2); \draw[ph] (0,0)--(0,-0.85);
    \node[tA] at (0,0){}; \node[seed] at (0,-0.95){};
    \coordinate (ez) at (1.1,0); \coordinate (ey) at (240:1.1); \coordinate (ex) at (120:1.1);
    \draw[mpo] (ez) to[out=-90,in=-30] (ey);
    \draw[mpo] (ey) to[out=150,in=210] (ex);
    \node[op,fill=black!8] at (ez){}; \node[op,fill=black!8] at (ey){}; \node[op,fill=black!8] at (ex){};
  \end{tikzpicture}}

\newcommand{\LinkMove}[2]{%
  \begin{tikzpicture}[dia,scale=0.42]
    \draw[zl] (0,0)--(2.8,0);
    \draw[xl] (0,0)--(120:1.0); \draw[yl] (0,0)--(240:1.0);
    \draw[xl] (2.8,0)--++(300:1.0); \draw[yl] (2.8,0)--++(60:1.0);
    \draw[ph] (0,0)--(0,0.95); \draw[ph] (2.8,0)--(2.8,0.95);
    \node[tA] at (0,0){}; \node[tB] at (2.8,0){};
    \if\relax\detokenize{#1}\relax\else \node[op] at (0.95,0){$#1$}; \fi
    \if\relax\detokenize{#2}\relax\else \node[op] at (1.85,0){$#2$}; \fi
  \end{tikzpicture}}

\newcommand{\HexTensor}[1]{%
  \begin{tikzpicture}[dia,scale=0.34]
    \ifnum#1=1 \hexfill{0}{0}{black!14} \fi
    \hexagon{0}{0}
    \draw[zl] (0:1)--(0:1.9); \draw[yl] (60:1)--(60:1.9); \draw[xl] (120:1)--(120:1.9);
    \draw[zl] (180:1)--(180:1.9); \draw[yl] (240:1)--(240:1.9); \draw[xl] (300:1)--(300:1.9);
    \hexsites{0}{0}
    \ifnum#1=1 \node[font=\scriptsize] at (0,0){$O$}; \fi
  \end{tikzpicture}}

\newcommand{\NormRow}[3]{%
  \begin{tikzpicture}[dia,scale=0.42]
    \foreach \x in {0,1,2,3,4} {\draw[yl] (1.1*\x,-1.45)--(1.1*\x,1.45);}
    \node[blk,minimum width=66pt,minimum height=12pt] at (2.2,0){$#1$};
    \ifnum#2=1 \draw[mpo] (-0.6,0.95)--(5.0,0.95);
      \foreach \x in {0,1,2,3,4} {\node[op,fill=black!8,minimum size=5.5pt] at (1.1*\x,0.95){};} \fi
    \ifnum#3=1 \draw[mpo] (-0.6,-0.95)--(5.0,-0.95);
      \foreach \x in {0,1,2,3,4} {\node[op,fill=black!8,minimum size=5.5pt] at (1.1*\x,-0.95){};} \fi
  \end{tikzpicture}}

\newcommand{\RowDiagram}[1]{%
  \begin{tikzpicture}[dia,scale=0.42]
    \foreach \m in {0,1,2,3} {
      \draw[xl] ({2*\m-1},0.6)--({2*\m},0); \draw[zl] ({2*\m},0)--({2*\m+1},0.6);
      \draw[yl] ({2*\m},0)--({2*\m},-1.0); \draw[yl] ({2*\m+1},0.6)--({2*\m+1},1.6);
      \node[tA] at ({2*\m},0){}; \node[tB] at ({2*\m+1},0.6){};}
    \draw[xl] (7,0.6)--(8,0);
    \if o#1
      \node[lab,left] at (-1,0.6){$0$}; \node[lab,right] at (8,0){$0$};
    \else
      \draw[xl] (8,0) .. controls (9.4,0) and (9.4,2.7) .. (3.5,2.7) .. controls (-2.4,2.7) and (-2.4,0.6) .. (-1,0.6);
      \node[op,fill=black!8] at (3.5,2.7){$\sv_g$};
    \fi
  \end{tikzpicture}}

\newcommand{\CellDefect}[1]{%
  \begin{tikzpicture}[dia,scale=0.42]
    \draw[xl] (-1,0.6)--(0,0); \draw[zl] (0,0)--(1,0.6); \draw[xl] (1,0.6)--(2,0);
    \draw[yl] (0,0)--(0,-1.0); \draw[yl] (1,0.6)--(1,1.6);
    \node[tA] at (0,0){}; \node[tB] at (1,0.6){};
    \if t#1 \node[op,fill=black!8,minimum size=5.5pt] at (1,1.15){}; \fi
    \if b#1 \node[op,fill=black!8,minimum size=5.5pt] at (0,-0.55){}; \fi
    \if l#1 \node[op,fill=black!8,minimum size=5.5pt] at (-0.5,0.3){}; \fi
    \if r#1 \node[op,fill=black!8,minimum size=5.5pt] at (1.5,0.3){}; \fi
  \end{tikzpicture}}

\definecolor{defect}{HTML}{994D8C}
\tikzset{
 wire/.style={draw=black!55,line width=.6pt},
 aux/.style={draw=defect,line width=.6pt,densely dashed},
 tensor/.style={blk,minimum width=12mm,minimum height=7mm},
 deformed/.style={tensor,draw=defect,fill=defect!8},
 region/.style={draw=black!50,dashed,rounded corners,inner sep=5pt}
}

\begin{document}
\title{Critical States with Chiral Entanglement Spectra from Local Constraints}
\author{Hyun-Yong Lee}
\email{hyunyong@korea.ac.kr}
\affiliation{Department of Applied Physics, Graduate School, Korea University, Sejong 30019, South Korea}
\affiliation{Center for Extreme Quantum Matter and Functionality, Sungkyunkwan University, Suwon 16419, South Korea}

\author{Naoki Kawashima}
\affiliation{Institute for Solid State Physics, The University of Tokyo, Kashiwa, Chiba 277-8581, Japan}
\affiliation{Trans-scale Quantum Science Institute, The University of Tokyo, Tokyo 113-0033, Japan}
\date{November 7, 2026}
\begin{abstract}
We present a protocol to construct critical quantum states with chiral entanglement spectra from local constraints.
Each tensor of a projected entangled-pair state obeys two constraints, conservation of a $\Z_N$ charge on the virtual legs and annihilation of the tensor by a linear combination of operators that shift the charge.
Both constraints are preserved under contraction, so that a $\Z_N$ analog of a fermion annihilation operator emerges collectively on the virtual legs at the boundary of any finite region with the topology of a disk and annihilates the tensor network of the region.
From the two constraints, we prove that the parent Hamiltonian becomes gapless on long tori.
We also prove that, on a torus, the state is self-dual up to a phase under a Kramers--Wannier-type transformation that exchanges the $\Z_N$ charge around one direction with the twist in the boundary conditions around the other.
Applying the protocol to the honeycomb lattice, we obtain critical states with Ising topological order for $N=2$.
For $N=3$, we find two critical phases in the space of variational parameters, with entanglement spectra of opposite chirality and with different anyon content, including a Fibonacci anyon in one of the phases.
Generalizing the protocol to continuous symmetries, we construct $SU(2)$-symmetric states on the square lattice with spin $1/2$ and spin $1$ at each site and find numerically a critical bulk and chiral entanglement spectra.
Finally, we prepare the $N=2$ state on the IBM Quantum processor by measuring plaquette operators derived from the tensors and confirm, through the Wilson loops around the torus, that the sector of the non-Abelian Ising anyon is produced, demonstrating that the protocol provides a prescription for quantum simulation.
\end{abstract}
\maketitle
\begingroup
\makeatletter
\let\l@subsection\@gobbletwo
\let\l@subsubsection\@gobbletwo
\makeatother
\tableofcontents
\endgroup

\section{Introduction}
\label{sec:introduction}

Chiral topological order is a defining feature of the fractional
quantum Hall effect. The bulk supports anyons, quasiparticles with fractional
statistics, while the edge carries gapless modes with a net direction of propagation~\cite{Wen1990,Kitaev2006}. Both the statistics of the anyons and the universal properties of the edge modes are fixed by the topological order~\cite{Kitaev2006}. In some topological orders, the anyons are non-Abelian and are of
particular interest for quantum information~\cite{Kitaev2003,Nayak2008}. A collection of
non-Abelian anyons that are far apart can encode a quantum state in the fusion space of the anyons,
and exchanging the anyons acts on the quantum state. The operations
available by braiding depend on the anyon species. Fibonacci anyons,
for example, allow arbitrary quantum gates to be approximated by
braiding alone~\cite{Freedman2002,Bonesteel2005}. A means of designing different
chiral topological orders would therefore offer control over both the
physics of the edge and the operations available in the bulk.

Quantum magnets offer a setting in which to pursue the design of chiral topological orders.
A spin analog of a bosonic
fractional quantum Hall state was constructed by taking a quantum Hall wave function
as the starting point~\cite{KalmeyerLaughlin1987,Tu2014}. The low levels of the entanglement spectrum (ES) can reveal the chiral edge theory~\cite{LiHaldane2008}, while momentum polarization probes the topological spins and the chiral central charge~\cite{Tu2013}. Directly on the lattice, a local deformation of a projected entangled-pair state (PEPS), a tensor network with one tensor on each site,
can produce a spin liquid with a chiral ES~\cite{Poilblanc2015}. A subsequent study found that the low entanglement
levels agree with the edge theory of the bosonic Laughlin state,
despite evidence for algebraically decaying singlet correlations
in the bulk~\cite{Poilblanc2015,Poilblanc2016}. Chiral spectra have also been obtained in PEPS for the same edge theory and for other edge theories, including edge theories of non-Abelian topological orders~\cite{Yang2015,Poilblanc2017,Chen2018,Chen2020,Chen2021,Hasik2022,Lee2020,Chen2026}, mostly by optimizing tensors that are allowed by the spin-rotation and lattice symmetries~\cite{Mambrini2016,Hackenbroich2018}.

In PEPS, the symmetries of the tensors carry over to the state, and more generally, a global property of the state can be traced back to a local property of the tensors if the local property is preserved when the tensors of many sites are contracted. A precedent comes from
$G$-injective PEPS, in which a group action on the virtual indices
can be moved through the tensors. On a torus, the action can be
carried around a noncontractible cycle to construct states in
different sectors~\cite{Schuch2010,Schuch2012,Poilblanc2012}. The sectors can also be identified from the ES and from the correlations~\cite{Schuch2013,Haegeman2015,Duivenvoorden2017}. With matrix product operator (MPO)
injectivity, the argument extends to a broader class of symmetries on the
virtual indices~\cite{Sahinoglu2021,Molnar2026}. A complementary precedent
comes from Gaussian fermionic PEPS, in which a local annihilation condition is related
to chiral entanglement modes
and to the gaplessness of a local parent Hamiltonian, a sum of local projectors that annihilate the PEPS~\cite{Wahl2013,Wahl2014,Dubail2015}.
For interacting spins, the challenge is to choose conditions strong
enough to constrain the many-body state while leaving enough freedom
for the topological order of the state to vary.

We propose a construction based on two equations for the tensor at
each vertex. The first equation expresses conservation of a $\Z_N$ charge, with $N\ge2$. The other is the annihilation of the tensor by a linear combination of operators that
shift the charge on the virtual legs. When neighboring tensors are contracted,
both equations continue to hold on the exterior legs of the
region formed by the tensors. We use the two equations to study the sectors on a
torus and to prove that the parent Hamiltonian becomes gapless as the length of the torus grows at constant circumference.
We also prove that, on a torus, the state is self-dual up to a phase under a Kramers--Wannier-type transformation that exchanges the $\Z_N$ charge around one direction with the twist in the boundary conditions around the other. By
varying the coefficients of the linear combination, we can then compare
states that obey the same constraints. For $N=3$ on the honeycomb lattice, we find numerically that varying the coefficients while keeping the form of the two constraints fixed gives critical states, in which equal-time correlations decay algebraically, with different anyon content. The edge theories differ, yet translation acts as an exact Kramers--Wannier self-duality on the entanglement Hamiltonian, the spectrum of which is the ES, for all coefficients, as in the Wen plaquette model~\cite{Ho2015}. The ES
gives access to the chiral boundary
theory~\cite{LiHaldane2008,Cirac2011,Arildsen2024}, while transformations among
the states on a torus provide an independent way to identify the
anyon content~\cite{Zhang2012}. The comparison is especially useful
when bulk correlations decay algebraically, since the interpretation
of the ES in terms of a bulk phase with a gap can no
longer be assumed. We find examples on both the honeycomb and square lattices where the bulk correlations decay algebraically and the ES is chiral.

A local construction can also serve as a prescription for a quantum
simulator. Topological order has been realized on quantum processors mainly through ground states of quantum double and string-net models~\cite{Satzinger2021,Iqbal2024D4,Xu2024Fib,Minev2025,Iqbal2025Qutrit}, whereas the tripartite entanglement that characterizes two-dimensional chiral states cannot be generated by sequential circuits~\cite{Fan2025NoGo}. For the states on the honeycomb lattice, which admit preparation by local measurements,
the initial state of each spin can be varied while the operators that are measured are kept fixed. The freedom to explore different
topological orders in the wave function is then available as a
control in the preparation itself.

In Sec.~\ref{sec:protocol}, we construct the tensors from the two
constraints and derive the bound on the gap of the parent Hamiltonian,
the structure of the states on the torus, and the representation by gauge projection.
In Sec.~\ref{sec:kitaev}, we study correlations and entanglement of
the states on the honeycomb lattice, which are related to the $\Z_N$ Kitaev model~\cite{Kitaev2006,Barkeshli2015,Lee2019,Chen2024,Chen2026},
for $N=2,3,4,5$ and compare states that obey the same constraints.
In Sec.~\ref{sec:su2}, we let a leg have multiple shift operators, for which the constraints have a continuous symmetry,
and in Sec.~\ref{sec:su2states}, we obtain states on the square lattice that are invariant under the group $SU(2)$ of spin rotations and relate the ES of the states to chiral spin liquids with spin $1/2$ and spin $1$~\cite{KalmeyerLaughlin1987,Greiter2009,Liu2018,Chen2018,Huang2022}.
In Sec.~\ref{sec:circuits}, we prepare the $N=2$ state by measurement on the IBM Quantum processor and measure the winding number around the torus.

\section{Local constraints and exact consequences}
\label{sec:protocol}
\newcommand{\prLocalWard}{%
\begin{tikzpicture}[dia,ph/.append style={line width=1.2pt},wire/.append style={line width=0.9pt,draw=black!30},x=1cm,y=1cm,
 lab/.append style={font=\fontsize{8}{9}\selectfont},
 op/.append style={font=\fontsize{8}{9}\selectfont,minimum size=9.5pt,inner sep=0.7pt},
 blk/.append style={font=\fontsize{8}{9}\selectfont}]
 \foreach \x in {0,2.45,4.9}{
  \node[blk,minimum width=41pt] at (\x,.72){$A_v$};
  \draw[ph] (\x,.94)--(\x,1.32);
  \foreach \dx in {-.52,0,.52}{\draw[wire] (\x+\dx,.5)--(\x+\dx,-.6);}}
 \foreach \p/\txt in {-.52/\sF_1,1.93/\sQ_1,2.45/\sF_2,4.38/\sQ_1,4.9/\sQ_2,5.42/\sF_3}{
  \node[op] at (\p,0){$\txt$};}
 \node at (1.225,.5){$+$};\node at (3.675,.5){$+$};
 \node at (6.0,.5){$=0$};
\end{tikzpicture}}
\newcommand{\prJoin}[1]{%
\begin{tikzpicture}[dia,ph/.append style={line width=1.2pt},wire/.append style={line width=0.9pt,draw=black!30},x=1cm,y=1cm,
 blk/.append style={font=\fontsize{8}{9}\selectfont}]
 \ifnum#1=1 \def\wx{2}\else\def\wx{1.2}\fi
 \pgfmathsetmacro\wl{\wx-.2}\pgfmathsetmacro\wr{\wx+.2}
 \foreach \x in {-.2,.2,\wl,\wr}{\draw[wire] (\x,-.15)--(\x,-.95);}
 \draw[wire] (0,0)--(\wx,0);
 \draw[ph] (0,.15)--(0,.7);\draw[ph] (\wx,.15)--(\wx,.7);
 \ifnum#1=1
  \draw[mpo] (-.2,-.6)--(.4,-.6) to[out=0,in=-90] (.78,0);\draw[mpo] (1.22,0) to[out=-90,in=180] (1.6,-.6)--(\wr,-.6);
  \node[op,fill=black!8] at (.78,0){};\node[op,fill=black!8] at (1.22,0){};
 \else
  \draw[mpo] (-.2,-.6)--(\wr,-.6);
 \fi
 \foreach \x in {-.2,.2,\wl,\wr}{\node[op,fill=black!8] at (\x,-.6){};}
 \node[blk,minimum width=22pt] at (0,0){$A_v$};
 \node[blk,minimum width=22pt] at (\wx,0){$A_w$};
\end{tikzpicture}}
\newcommand{\prJoinRev}[1]{%
\begin{tikzpicture}[dia,ph/.append style={line width=1.2pt},wire/.append style={line width=0.9pt,draw=black!30},x=1cm,y=1cm,
 blk/.append style={font=\fontsize{8}{9}\selectfont},
 opw/.style={op,fill=black!8,font=\fontsize{8}{9}\selectfont,inner sep=0.3pt},
 la/.style={decorate,decoration={markings,mark=at position 0.5 with {\arrow{Stealth[length=4pt]}}}}]
 \ifnum#1=1 \def\wx{2.2}\else\def\wx{1.2}\fi
 \pgfmathsetmacro\wl{\wx-.2}\pgfmathsetmacro\wr{\wx+.2}
 \foreach \x in {-.2,.2,\wl,\wr}{\draw[wire] (\x,-.15)--(\x,-.95);}
 \draw[wire] (0,0)--(\wx,0);
 \draw[ph] (0,.15)--(0,.7);\draw[ph] (\wx,.15)--(\wx,.7);
 \ifnum#1=1
  \path[la] (.56,0)--(.72,0);\path[la] (1.67,0)--(1.83,0);
  \draw[mpo] (-.2,-.6)--(.45,-.6) to[out=0,in=-90] (.85,0);\draw[mpo] (1.35,0) to[out=-90,in=180] (1.75,-.6)--(\wr,-.6);
  \node[op,fill=black!8] at (.85,0){};\node[opw] at (1.35,0){$\omega$};
 \else
  \path[la] (.59,0)--(.75,0);
  \draw[mpo] (-.2,-.6)--(\wr,-.6);
 \fi
 \foreach \x in {-.2,.2}{\node[op,fill=black!8] at (\x,-.6){};}
 \foreach \x in {\wl,\wr}{\node[opw] at (\x,-.6){$\omega$};}
 \node[blk,minimum width=22pt] at (0,0){$A_w$};
 \node[blk,minimum width=22pt] at (\wx,0){$A_v$};
\end{tikzpicture}}
\newcommand{\prOrder}[4]{%
\begin{tikzpicture}[dia,ph/.append style={line width=1.2pt},wire/.append style={line width=0.9pt,draw=black!30},x=1cm,y=1cm,
 lab/.append style={font=\fontsize{8}{9}\selectfont},
 blk/.append style={font=\fontsize{8}{9}\selectfont}]
 \foreach \x in {-.55,0,.55}{\draw[wire] (\x,-.15)--(\x,-.95);}
 \draw[ph] (0,.15)--(0,.7);
 \draw[mpo] (-.55,-.6)--(.55,-.6);
 \node[op,fill=black!8] at (-.55,-.6){};\node[op,fill=black!8] at (0,-.6){};
 \node[op,fill=black!8,font=\fontsize{8}{9}\selectfont,inner sep=1pt] at (.55,-.6){#4};
 \node[blk,minimum width=44pt] at (0,0){$A_v$};
 \node[lab,below] at (-.55,-.95){$#1$};\node[lab,below] at (0,-.95){$#2$};\node[lab,below] at (.55,-.95){$#3$};
\end{tikzpicture}}
\definecolor{prseam}{HTML}{994D8C}
\definecolor{prproj}{HTML}{2A9D5C}
\tikzset{prgrid/.style={dia,x=1cm,y=1cm,
 wire/.style={draw=black!45,line width=.65pt},
 lab/.style={font=\fontsize{8}{9}\selectfont,inner sep=1pt},
 site/.style={circle,draw=black,fill=white,line width=.55pt,
 minimum size=4.5pt,inner sep=0pt}}}
\newcommand{\prPeriodicLattice}[1][prseam]{%
 \fill[black!6,rounded corners=1.5pt] (0,.87) rectangle (2.55,1.23);
 \foreach \x in {.35,.97,1.59,2.21}{\draw[wire] (\x,0)--(\x,2.1);}
 \foreach \y in {.35,1.05,1.75}{
  \draw[wire] (.35,\y)--(2.21,\y);
  \draw[#1,line width=.65pt] (0,\y)--(.35,\y);
  \draw[#1,line width=.65pt] (2.21,\y)--(2.55,\y);}
 \foreach \y in {.35,1.05,1.75}{
  \foreach \x in {.35,.97,1.59,2.21}{\node[site] at (\x,\y){};}}
}
\newcommand{\prRegularCuts}{%
\begin{tikzpicture}[prgrid]
 \foreach \x in {.35,.97,1.59,2.21}{\draw[wire] (\x,0)--(\x,2.1);}
 \foreach \y in {.35,1.05,1.75}{\draw[wire] (0,\y)--(2.55,\y);}
 \foreach \x in {0,2.55}{
  \draw[black!65,line width=.6pt,
   postaction={decorate},decoration={markings,
   mark=at position .35 with {\arrow{Latex[length=4pt]}}}]
   (\x,0)--(\x,2.1);}
 \foreach \y in {0,2.1}{
  \draw[black!65,line width=.6pt,
   postaction={decorate},decoration={markings,
   mark=at position .48 with {\arrow{Latex[length=4pt]}},
   mark=at position .55 with {\arrow{Latex[length=4pt]}}}]
   (0,\y)--(2.55,\y);}
 \foreach \y in {.35,1.05,1.75}{
  \foreach \x in {.35,.97,1.59,2.21}{\node[site] at (\x,\y){};}}
 \draw[<->,>=Latex,black!65,line width=.5pt] (0,-.35)--(2.55,-.35)
  node[lab,midway,below=2pt]{$L$};
 \draw[<->,>=Latex,black!65,line width=.5pt] (-.35,0)--(-.35,2.1)
  node[lab,midway,left=2pt]{$H$};
\end{tikzpicture}}

\newcommand{\prKchain}{%
\begin{tikzpicture}[dia,baseline=-0.55ex,wire/.append style={line width=0.9pt,draw=black!30},x=1cm,y=1cm,
 op/.append style={font=\fontsize{8}{9}\selectfont,minimum size=9.5pt,inner sep=0.7pt}]
 \foreach \x in {0,.6,1.6}{\draw[wire] (\x,.4)--(\x,-.4);}
 \node[op] at (0,0){$\sQ_1$};\node[op] at (.6,0){$\sQ_2$};\node[op] at (1.6,0){$\sQ_{n_v}$};
 \node at (1.07,0){$\cdots$};
\end{tikzpicture}}
\newcommand{\prEmpo}{%
\begin{tikzpicture}[dia,baseline=-0.55ex,wire/.append style={line width=0.9pt,draw=black!30},x=1cm,y=1cm,
 lab/.append style={font=\fontsize{8}{9}\selectfont}]
 \foreach \x in {0,.6,1.6}{\draw[wire] (\x,.4)--(\x,-.4);}
 \draw[mpo] (0,0)--(.88,0);\draw[mpo,densely dotted] (.93,0)--(1.27,0);\draw[mpo] (1.32,0)--(1.6,0);
 \foreach \x in {0,.6,1.6}{\node[op,fill=black!8] at (\x,0){};}
 \foreach \x/\t in {0/1,.6/2,1.6/n_v}{\node[lab,below] at (\x,-.4){$\t$};}
\end{tikzpicture}}
\newcommand{\prWbox}{%
\begin{tikzpicture}[dia,baseline=-0.55ex,wire/.append style={line width=0.9pt,draw=black!30},x=1cm,y=1cm,
 lab/.append style={font=\fontsize{8}{9}\selectfont}]
 \draw[wire] (0,.4)--(0,-.4);\draw[mpo] (-.4,0)--(.4,0);
 \node[op,fill=black!8] at (0,0){};
 \node[lab,below] at (0,-.4){$\ell$};
\end{tikzpicture}}
\newcommand{\prWend}[3]{%
\begin{tikzpicture}[dia,baseline=-0.55ex,wire/.append style={line width=0.9pt,draw=black!30},x=1cm,y=1cm,
 lab/.append style={font=\fontsize{8}{9}\selectfont}]
 \draw[wire] (0,.4)--(0,-.4);\draw[mpo] (#1,0)--(#2,0);
 \node[op,fill=black!8] at (0,0){};
 \node[lab,below] at (0,-.4){$#3$};
\end{tikzpicture}}
\newcommand{\prPbox}{%
\begin{tikzpicture}[dia,baseline=-0.55ex,wire/.append style={line width=0.9pt,draw=black!30},x=1cm,y=1cm,
 lab/.append style={font=\fontsize{8}{9}\selectfont}]
 \draw[wire] (0,.4)--(0,-.4);\draw[mpo,draw=prproj] (-.4,0)--(.4,0);
 \node[op,fill=prproj!40] at (0,0){};
\end{tikzpicture}}
\newcommand{\prQbox}{%
\begin{tikzpicture}[dia,baseline=-0.55ex,x=1cm,y=1cm]
 \draw[mpo,draw=prproj] (-.4,0)--(.4,0);
 \fill[prproj] (0,0) circle[radius=1.9pt];
\end{tikzpicture}}
\newcommand{\prDefectInsertion}{%
\begin{tikzpicture}[dia,x=1cm,y=1cm,
 ph/.append style={line width=1.2pt},
 wire/.style={draw=black!30,line width=.9pt},
 blk/.append style={font=\fontsize{8}{9}\selectfont},
 lab/.append style={font=\fontsize{8}{9}\selectfont}]
 \foreach \x in {0,2.4,4.8}{
  \draw[ph] (\x,.15)--(\x,.68);
  \foreach \dx in {-.5,0,.5}{\draw[wire] (\x+\dx,0)--(\x+\dx,-1.0);}}
 \node[blk,minimum width=43pt,minimum height=12pt] at (0,0){$A_v$};
 \node[blk,fill=black!12,minimum width=43pt,minimum height=12pt] at (2.4,0){$D_v$};
 \node[blk,minimum width=43pt,minimum height=12pt] at (4.8,0){$A_v$};
 \node[blk,fill=black!12,minimum width=43pt,minimum height=12pt] at (4.8,-.62){$\mathcal C_v$};
 \draw[->,>=Latex,line width=.6pt] (1.0,-.22)--(1.4,-.22);
 \node at (3.6,-.22){$=$};
\end{tikzpicture}}
\newcommand{\prDefectSupport}{%
\begin{tikzpicture}[dia,x=1cm,y=1cm,
 ph/.append style={line width=1.2pt},
 wire/.style={draw=black!30,line width=.9pt},
 blk/.append style={font=\fontsize{8}{9}\selectfont}]
 \foreach \x in {0,3.4}{
  \foreach \dx in {-.5,0,.5}{\draw[ph] (\x+\dx,0)--(\x+\dx,.68);}
  \foreach \dx in {-.6,-.2,.2,.6}{\draw[wire] (\x+\dx,0)--(\x+\dx,-1.05);}}
 \node[blk,fill=black!12,minimum width=52pt,minimum height=13pt] at (0,0){$A_R\mathopen{\textup{[}}D_v\mathclose{\textup{]}}$};
 \node[blk,minimum width=52pt,minimum height=13pt] at (3.4,0){$A_R$};
 \node[blk,fill=black!12,minimum width=52pt,minimum height=13pt] at (3.4,-.65){$\mathcal C_R$};
 \node at (-1.5,-.22){$\displaystyle\sum_{v\in R}$};
 \node at (1.7,-.22){$=$};
\end{tikzpicture}}
\newcommand{\prDefectPositions}{%
\begin{tikzpicture}[prgrid]
 \prPeriodicLattice[wire]
 \foreach \y in {.35,1.05,1.75}{
  \foreach \x in {-.1,-.2,-.3,2.65,2.75,2.85}{
   \fill[black!45] (\x,\y) circle[radius=.45pt];}}
 \foreach \x in {.35,.97,1.59,2.21}{
  \foreach \y in {-.1,-.2,-.3,2.2,2.3,2.4}{
   \fill[black!45] (\x,\y) circle[radius=.45pt];}}
 \fill[white] (1.59,1.05) circle[radius=4.25pt];
 \node[site,minimum size=8.5pt,
  pattern={Lines[angle=45,distance=1.7pt,line width=.3pt]},
  pattern color=black] at (1.59,1.05){};
 \node[lab,font=\fontsize{6.5}{7.5}\selectfont,inner sep=.5pt]
  at (1.90,.76){$(x,y)$};
\end{tikzpicture}}
\newcommand{\prGradient}{%
\begin{tikzpicture}[dia,ph/.append style={line width=1.2pt},wire/.append style={line width=0.9pt,draw=black!30},x=1cm,y=1cm,
 lab/.append style={font=\fontsize{8}{9}\selectfont},
 blk/.append style={font=\fontsize{8}{9}\selectfont}]
 \foreach \x/\l/\r [count=\i] in {0/\bar D/\bar A,3.2/\bar A/\bar D}{
  \node[blk,minimum width=20pt] (a\i) at (\x,0){$\l$};
  \node[blk,minimum width=20pt] (b\i) at (\x+1.05,0){$\r$};
  \draw[wire] (a\i.east)--(b\i.west);
  \draw[wire] (a\i.west)--(\x-.65,0);
  \draw[wire] (b\i.east)--(\x+1.7,0);
  \node[blk,minimum width=44pt] at (\x+.525,.95){$h_R$};
  \draw[ph] (\x,.19)--(\x,.75);\draw[ph] (\x+1.05,.19)--(\x+1.05,.75);
  \draw[ph] (\x,1.15)--(\x,1.55);\draw[ph] (\x+1.05,1.15)--(\x+1.05,1.55);}
 \node at (2.12,.65){$+$};\node at (5.4,.65){$=0$};
\end{tikzpicture}}
\newcommand{\prPhysicalRow}{%
\begin{tikzpicture}[dia,ph/.append style={line width=1.2pt},wire/.append style={line width=0.9pt,draw=black!30},x=1cm,y=1cm,
 lab/.append style={font=\fontsize{8}{9}\selectfont},
 blk/.append style={font=\fontsize{8}{9}\selectfont},
 op/.append style={font=\fontsize{8}{9}\selectfont}]
 \node[blk,draw=defect] (d) at (0,0){$\bar D$};
 \draw[wire] (d.west)--(-.7,0);\draw[wire] (d.east)--(.7,0);
 \draw[ph] (d.north)--(0,1.65);
 \node at (1.25,.8){$=$};
 \node[blk,draw=defect] (dd) at (3,0){$\bar D$};
 \node[op] (q) at (3,.65){$P^{\perp}_{\rm phys}$};
 \node[blk,minimum width=70pt] (r) at (3,1.25){$\bar D(P^{\perp}_{\rm phys}\bar D)^+$};
 \draw[wire] (dd.west)--(2.3,0);\draw[wire] (dd.east)--(3.7,0);
 \draw[ph] (dd.north)--(q.south);\draw[ph] (q.north)--(r.south);
 \draw[ph] (r.north)--(3,1.85);
\end{tikzpicture}}
\newcommand{\prGram}{%
\begin{tikzpicture}[dia,ph/.append style={line width=1.2pt},wire/.append style={line width=0.9pt,draw=black!30},x=1cm,y=1cm,
 lab/.append style={font=\fontsize{8}{9}\selectfont},
 blk/.append style={font=\fontsize{8}{9}\selectfont}]
 \node[blk,minimum width=30pt] (b) at (0,.45){$\overline{A_{\rm L}}$};
 \node[blk,minimum width=30pt] (a) at (0,-.45){$A_{\rm L}$};
 \draw[ph] (b.west)--(-.9,.45)--(-.9,-.45)--(a.west);
 \node[lab,left] at (-.9,0){physical};
 \draw[wire] (b.east)--(1.1,.45) node[lab,right]{$\alpha$};
 \draw[wire] (a.east)--(1.1,-.45) node[lab,right]{$\beta$};
\end{tikzpicture}}
\newcommand{\sqLocalDiagram}{%
\begin{tikzpicture}[dia,ph/.append style={line width=1.2pt},wire/.append style={line width=0.9pt,draw=black!30},x=1cm,y=1cm,
 lab/.append style={font=\fontsize{8}{9}\selectfont},
 op/.append style={font=\fontsize{8}{9}\selectfont}]
 \node[tA,minimum size=10pt] (a) at (0,0){};
 \draw[wire] (a)--(.75,0) node[lab,right]{$+,1$};
 \draw[wire] (a)--(0,.75) node[lab,above]{$-,c_{\rm u}$};
 \draw[wire] (a)--(-.75,0) node[lab,left]{$+,c_{\rm l}$};
 \draw[wire] (a)--(0,-.75) node[lab,below]{$-,c_{\rm d}$};
 \draw[ph] (a)--(.63,.63) node[lab,right]{$s$};
 \node[tA] (u) at (2.2,0){};\node[tB] (v) at (3.7,0){};
 \draw[wire] (u)--(v);\node[op] at (2.95,0){$\sZ$};
 \node[tA] (w) at (4.6,.55){};\node[tB] (z) at (4.6,-.55){};
 \draw[wire] (w)--(z);
\end{tikzpicture}}
\newcommand{\prDefectPair}[1]{%
\begin{tikzpicture}[dia,baseline=-0.55ex,ph/.append style={line width=1.2pt},wire/.append style={line width=0.9pt,draw=black!30},x=1cm,y=1cm,
 blk/.append style={font=\fontsize{8}{9}\selectfont}]
 \ifnum#1=0 \def\wy{-1.05}\else\def\wy{-.7}\fi
 \foreach \x in {-.2,.2,1.0,1.4}{\draw[wire] (\x,-.15)--(\x,\wy);}
 \draw[wire] (0,0)--(1.2,0);
 \draw[ph] (0,.15)--(0,.7);\draw[ph] (1.2,.15)--(1.2,.7);
 \ifnum#1=0
  \node[blk,fill=black!12,minimum width=58pt,minimum height=12pt] at (.6,-.62){$\mathcal C_R$};
 \fi
 \ifnum#1=1 \node[blk,fill=black!12,minimum width=22pt] at (0,0){$D_v$};
 \else \node[blk,minimum width=22pt] at (0,0){$A_v$};\fi
 \ifnum#1=2 \node[blk,fill=black!12,minimum width=22pt] at (1.2,0){$D_w$};
 \else \node[blk,minimum width=22pt] at (1.2,0){$A_w$};\fi
\end{tikzpicture}}
\newcommand{\prPullThrough}{%
\begin{tikzpicture}[dia,x=1cm,y=1cm]
 \foreach \x in {-1.3,-.3,1.3}{
  \draw[wire,draw=black!30,line width=.9pt] (\x,0)--(\x,-1.8);}
 \node[lab] at (.5,-1.05){$\cdots$};
 \draw[ph,line width=1.2pt] (0,0)--(0,1.3);
 \node[op,minimum width=21pt,minimum height=13pt] at (0,.72){$O_v$};
 \node[blk,minimum width=90pt,minimum height=15pt] at (0,0){$A_v$};
 \node at (2.05,-.25){$=$};
 \begin{scope}[xshift=4.1cm]
  \foreach \x in {-1.3,-.3,1.3}{
   \draw[wire,draw=black!30,line width=.9pt] (\x,0)--(\x,-1.8);}
  \node[lab] at (.5,-.75){$\cdots$};
  \node[lab] at (.5,-1.35){$\cdots$};
  \draw[ph,line width=1.2pt] (0,0)--(0,1.3);
  \foreach \x/\i in {-1.3/1,-.3/2,1.3/{n_v}}{
   \node[op,minimum width=19pt,minimum height=15pt]
    at (\x,-.75){$\sX_{\i}^{\beta_{\i}}$};
   \node[op,minimum width=19pt,minimum height=15pt]
    at (\x,-1.35){$\sZ_{\i}^{\alpha_{\i}}$};}
  \node[blk,minimum width=90pt,minimum height=15pt] at (0,0){$A_v$};
 \end{scope}
\end{tikzpicture}}
\newcommand{\prLocalAction}{%
\begin{tikzpicture}[dia,baseline=-0.55ex,x=1cm,y=1cm]
 \foreach \x/\b in {-.75/{\beta_1},-.25/{\beta_2},.75/{\beta_{n_v}}}{
  \draw[wire,draw=black!30,line width=.9pt] (\x,0)--(\x,-.58)
   node[lab,below=3pt]{$\b$};
  \fill[black] (\x,-.58) circle[radius=1.6pt];}
 \node[lab] at (.25,-.43){$\cdots$};
 \draw[ph,line width=1.2pt] (0,0)--(0,.67);
 \node[blk,minimum width=54pt,minimum height=15pt] at (0,0){$A_v$};
 \node at (1.45,0){$=$};
 \begin{scope}[xshift=2.9cm]
  \foreach \x in {-.75,-.25,.75}{
   \draw[wire,draw=black!30,line width=.9pt] (\x,0)--(\x,-.58)
    node[lab,below=3pt]{$0$};
   \fill[black] (\x,-.58) circle[radius=1.6pt];}
  \node[lab] at (.25,-.43){$\cdots$};
  \draw[ph,line width=1.2pt] (0,0)--(0,1.25);
  \node[op,minimum width=21pt,minimum height=13pt] at (0,.72){$O_v(\{\beta_\ell\})$};
  \node[blk,minimum width=54pt,minimum height=15pt] at (0,0){$A_v$};
 \end{scope}
\end{tikzpicture}}
\newcommand{\prTorusFrame}[1]{%
 \foreach \x in {0,#1}{
  \draw[black!65,line width=.6pt,
   postaction={decorate},decoration={markings,
   mark=at position .35 with {\arrow{Latex[length=4pt]}}}]
   (\x,0)--(\x,2.1);}
 \foreach \y in {0,2.1}{
  \draw[black!65,line width=.6pt] (0,\y)--(#1,\y);
  \draw[black!65,line width=.6pt,-{Latex[length=4pt]}] (1.05,\y)--(1.224,\y);
  \draw[black!65,line width=.6pt,-{Latex[length=4pt]}] (1.224,\y)--(1.4025,\y);}}
\newcommand{\prSectors}{%
\begin{tikzpicture}[prgrid,
 op/.append style={font=\fontsize{7}{8}\selectfont,minimum size=9.5pt,inner sep=.6pt}]
 \foreach \x in {.35,.97,1.59,2.21}{\draw[wire] (\x,0)--(\x,2.1);}
 \foreach \y in {.35,1.05,1.75}{\draw[wire] (0,\y)--(2.95,\y);}
 \prTorusFrame{2.95}
 \draw[mpo,draw=prproj] (0,1.4)--(2.95,1.4);
 \foreach \x in {.35,.97,1.59,2.21}{
  \node[op,fill=prproj!40,minimum size=5.5pt] at (\x,1.4){};}
 \fill[prproj] (.66,1.4) circle[radius=1.9pt];
 \foreach \y in {.35,1.05,1.75}{
  \node[op] at (2.6,\y){$\sQ^g$};}
 \foreach \y in {.35,1.05,1.75}{
  \foreach \x in {.35,.97,1.59,2.21}{\node[site] at (\x,\y){};}}
 \node[lab,anchor=west,text=prproj] at (3.05,1.4){$\mathcal P_q$};
\end{tikzpicture}}
\newcommand{\prRowAnnihilation}{%
\begin{tikzpicture}[prgrid]
 \fill[black!6,rounded corners=1.5pt] (.12,-.18) rectangle (2.44,.18);
 \foreach \x in {.35,.97,1.59,2.21}{\draw[wire] (\x,-.66)--(\x,.66);}
 \draw[wire] (-.42,0)--(2.98,0);
 \draw[mpo,rounded corners=3pt] (-.16,0)--(-.16,.42)--(2.72,.42)--(2.72,-.42)--(.35,-.42);
 \foreach \x in {.35,.97,1.59,2.21}{
  \node[op,fill=black!8,minimum size=5.5pt] at (\x,.42){};
  \node[op,fill=black!8,minimum size=5.5pt] at (\x,-.42){};}
 \node[op,fill=black!8,minimum size=5.5pt] at (-.16,0){};
 \node[op,fill=black!8,minimum size=5.5pt] at (2.72,0){};
 \foreach \x in {.35,.97,1.59,2.21}{\node[site] at (\x,0){};}
\end{tikzpicture}}
\newcommand{\prRowTerm}[4]{%
\begin{tikzpicture}[prgrid,
 op/.append style={font=\fontsize{7}{8}\selectfont,minimum size=9.5pt,inner sep=.8pt}]
 \draw[wire,rounded corners=5pt] (-.76,0)--(-1.46,0)--(-1.46,-1.38)--(1.46,-1.38)--(1.46,0)--(.76,0);
 \foreach \x in {-.6,-.2,.2,.6}{\draw[wire] (\x,-.93)--(\x,.95);}
 \draw[black,line width=2.2pt,line cap=round] (-.6,.95)--(.6,.95);
 \draw[black,line width=2.2pt,line cap=round] (-.6,-.93)--(.6,-.93);
 \node[lab,anchor=west] at (.72,.95){$|#2\rangle$};
 \node[lab,anchor=west] at (.72,-.93){$|#3\rangle$};
 \ifnum#1=1 \node[op] at (0,-1.38){$\sQ$}; \fi
 \if a#4
  \node[op] at (-1.08,0){$\sF_{\ell}$};
 \fi
 \if c#4
  \node[op] at (-1.08,0){$\sQ_{\ell}$};
  \foreach \x in {-.6,-.2,.2,.6}{\node[op,minimum size=8.5pt,font=\fontsize{6.5}{7}\selectfont] at (\x,.5){$\sQ$};}
  \node[op] at (1.08,0){$\sF_{\ell'}$};
 \fi
 \if u#4
  \node[op] at (-1.08,0){$\sQ_{\ell}$};
  \draw[mpo] (-.6,.5)--(.6,.5);
  \foreach \x in {-.6,-.2,.2,.6}{\node[op,fill=black!8,minimum size=5.5pt] at (\x,.5){};}
  \node[lab,anchor=east] at (-.74,.5){$\mathcal F_{\mathcal U}$};
 \fi
 \if d#4
  \node[op] at (-1.08,0){$\sQ_{\ell}$};
  \foreach \x in {-.6,-.2,.2,.6}{\node[op,minimum size=8.5pt,font=\fontsize{6.5}{7}\selectfont] at (\x,.5){$\sQ$};}
  \node[op] at (1.08,0){$\sQ_{\ell'}$};
  \draw[mpo] (-.6,-.5)--(.6,-.5);
  \foreach \x in {-.6,-.2,.2,.6}{\node[op,fill=black!8,minimum size=5.5pt] at (\x,-.5){};}
  \node[lab,anchor=east] at (-.74,-.5){$\mathcal F_{\mathcal D}$};
 \fi
 \node[blk,minimum width=46pt] at (0,0){$A_{\rm row}$};
\end{tikzpicture}}
\newcommand{\prWindingPath}{%
\begin{tikzpicture}[prgrid]
 \foreach \x in {.35,.97,1.59,2.21}{\draw[wire] (\x,0)--(\x,2.1);}
 \foreach \y in {.35,1.05,1.75}{\draw[wire] (0,\y)--(2.55,\y);}
 \prTorusFrame{2.55}
 \draw[prseam,line width=1.2pt] (1.59,0)--(1.59,2.1);
 \foreach \y in {.35,1.05,1.75}{
  \foreach \x in {.35,.97,1.59,2.21}{\node[site] at (\x,\y){};}}
 \foreach \y in {.35,1.05,1.75}{
  \node[circle,draw=black,fill=black,line width=.55pt,
   minimum size=5pt,inner sep=0pt] at (1.59,\y){};}
\end{tikzpicture}}
\newcommand{\kfTransfer}{%
\begin{tikzpicture}[dia,x=1cm,y=1cm,
 blk/.append style={font=\fontsize{8}{9}\selectfont},
 op/.append style={font=\fontsize{8}{9}\selectfont,minimum size=9.5pt,inner sep=0.7pt},
 lab/.append style={font=\fontsize{8}{9}\selectfont}]
 \draw[yl,rounded corners=3pt] (-.55,0)--(4.05,0)--(4.05,-.8)--(-.55,-.8)--cycle;
 \foreach \x in {0,.9,2.5}{\draw[zl] (\x,-.5)--(\x,.5);}
 \node[lab,fill=white,inner sep=2pt] at (1.7,0){$\cdots$};
 \foreach \x/\r in {0/1,.9/2,2.5/L}{
  \node[blk,minimum width=17pt,minimum height=13pt] at (\x,0){$M$};
  \node[lab,anchor=south] at (\x,.5){$\r$};}
 \node[op] at (3.35,0){$Z^\theta$};
\end{tikzpicture}}

\begin{figure*}[t]
 \centering
 \includegraphics[width=\textwidth]{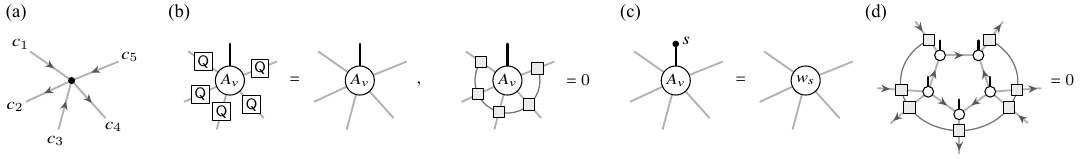}
 \caption{Construction of the tensors, shown for a vertex with five legs. (a)~Each virtual leg $\ell$ has a type $s_\ell=\pm$, drawn as an arrow into ($+$) or out of ($-$) the vertex, and a weight $c_\ell$. (b)~The tensor $A_v$ is invariant under the product of $\sQ_\ell$ over the virtual legs (white boxes) and is annihilated by $\mathcal F_v$ (gray boxes joined by a line). (c)~For each value $s$ of the physical index, $A_v$ is a solution $\langle w_s|$ of the two equations in (b). (d)~Legs of type $+$ are contracted with legs of type $-$, and the second equation in (b) holds on the legs left uncontracted. Black lines are physical legs, and gray lines are virtual legs.}
 \label{pr:fig:protocol}
\end{figure*}

We define a projected entangled-pair state (PEPS) on a two-dimensional lattice. Each vertex $v$ of the lattice carries a tensor $A_v$ with one physical leg and $n_v$ virtual legs. Contracting the virtual legs along the links defines the state $|\Psi\rangle$. 
To construct $A_v$, we choose operators on the virtual legs and solve the linear equations imposed by local constraints, which is at the heart of our protocol as schematically illustrated in Fig.~\ref{pr:fig:protocol}.

\subsection{Operators on virtual legs and two local constraints}

Let $N\ge2$ and $\omega=e^{2\pi i/N}$, and let $\sX$ and $\sZ$ be the generalized Pauli
shift and clock matrices on $\C^N$, with $\sZ\sX=\omega\sX\sZ$. Operators on a single virtual leg are denoted in sans-serif type throughout the paper, while operators acting on multiple virtual legs are denoted in calligraphic type. Each $N$-dimensional
virtual leg $\ell$ carries a type $s_\ell=\pm1$ and a weight $c_\ell\in\C\setminus\{0\}$. The
type can be read as the direction of the $\Z_N$ charge flow through the leg,
drawn in Fig.~\ref{pr:fig:protocol}(a) as an arrow into ($s_\ell=+1$) or out of
($s_\ell=-1$) the vertex. Together the type and the weight fix the charge
operator $\sQ_\ell$ and the weighted shift operator $\sF_\ell$ of the leg:
\begin{equation}
 \begin{aligned}
 s_\ell=+1:&\quad \sQ_\ell=\sZ,\quad \sF_\ell=s_\ell c_\ell\sX^{-1},\\
 s_\ell=-1:&\quad \sQ_\ell=\sZ^{-1},\quad \sF_\ell=s_\ell c_\ell\sX\sZ^{-1}.
 \end{aligned}
 \label{pr:legtypes}
\end{equation}
Both types ($s_\ell = \pm1$) obey the identities
\begin{equation}
 \begin{gathered}
 \sQ_\ell^N=\I,\qquad \sQ_\ell\sF_\ell=\omega^{-1}\sF_\ell\sQ_\ell, \qquad
 \sF_\ell^N=s_\ell c_\ell^N.
 \end{gathered}
 \label{pr:edge}
\end{equation}
By $\sQ_\ell^N=\I$, the eigenvalues of $\sQ_\ell$ are powers of $\omega$, and the eigenvalue $\omega^q$ corresponds to the charge $q\in\Z_N$ on the leg.
For example, for $N=2$ the operators $\sX$ and $\sZ$ are the Pauli matrices: $\sQ_\ell=\sZ$, $\sF_\ell=c_\ell\sX$ for $s_\ell=+1$ and $\sF_\ell=c_\ell\sZ\sX=ic_\ell\sY$ for
$s_\ell=-1$, so that $\sF_\ell^2=s_\ell c_\ell^2$.

At a vertex $v$ we choose a cyclic order of the $n_v$ virtual legs,
labeling the legs $\ell=1,\ldots,n_v$ in the
order, and define the total charge $\mathcal Q_v$ and the shift operator $\mathcal F_v$,
\begin{equation}
 \begin{aligned}
 \mathcal Q_v&=\prod_{\ell=1}^{n_v}\sQ_\ell=\prKchain,\\
 \mathcal F_v&=\sum_{\ell=1}^{n_v}\sQ_1\cdots\sQ_{\ell-1}\sF_\ell=\prEmpo,
 \end{aligned}
 \label{pr:vertexops}
\end{equation}
where
\begin{equation}
 \begin{gathered}
 \prWend{0}{.4}{1}=\begin{pmatrix}\sQ_1\\\sF_1\end{pmatrix}^T,\quad
 \prWbox=\begin{pmatrix}\sQ_\ell&\sF_\ell\\0&1\end{pmatrix},
 \quad
 \prWend{-.4}{0}{n_v}=\begin{pmatrix}\sF_{n_v}\\1\end{pmatrix}.
 \end{gathered}
 \label{pr:mpotensor}
\end{equation}
Each shift $\sF_\ell$ in $\mathcal F_v$ is thus multiplied by the string of charges $\sQ_1\cdots\sQ_{\ell-1}$ on the preceding legs.
Two summands of $\mathcal F_v$ therefore commute up to a factor $\omega$ that depends only on the order of the two summands.
For $N=2$ the summands are Jordan--Wigner Majorana operators multiplied by $c_\ell$ or $ic_\ell$.
For general $N$, the summands obey the exchange relation of $\Z_N$ parafermion operators~\cite{Fradkin1980}.
We require the PEPS tensor $A_v$, which
maps the virtual legs to the physical leg, to satisfy 
the following two constraints, referred to as the {\it charge constraint} and
the {\it annihilation constraint}, respectively:
\begin{equation}
 A_v\mathcal Q_v=A_v,\qquad A_v\mathcal F_v=0,
 \label{pr:local}
\end{equation}
shown graphically in Fig.~\ref{pr:fig:protocol}(b). 
A phase in the charge constraint, $A_v\mathcal Q_v=\omega^{q}A_v$, can be removed by a gauge transformation.
For three legs the annihilation constraint reads
\begin{equation}
 \prLocalWard
 \label{pr:construction}
\end{equation}
Black upper lines are physical legs, and gray lower lines are the virtual legs in the chosen leg order.

A nonzero solution of the annihilation constraint exists only if the weights satisfy a condition.
Since two summands of $\mathcal F_v$ commute up to a factor $\omega$, the root-of-unity binomial identity gives $\mathcal F_v^N=\sum_{\ell\in v} \sF_\ell^N = \sum_{ \ell \in v} s_\ell c_\ell^N$, which for $N=2$ follows from the anticommutation of the Majorana operators. 
If $\sum_{\ell\in v} s_\ell c_\ell^N\ne0$, $\mathcal F_v$ is invertible and the annihilation
constraint implies $A_v=0$. A nontrivial tensor therefore requires the weights $\{ c_\ell \}$ to satisfy
\begin{equation}
 \mathcal F_v^N=\sum_{\ell=1}^{n_v} \sF_\ell^N =\sum_{\ell=1}^{n_v} s_\ell c_\ell^N=0
 \label{pr:balance}
\end{equation}
for all $v$, which we call the {\it balance condition}. 
Then, $\mathcal F_v$ is nilpotent, although $\sF_\ell$ on each leg $\ell$ is invertible because
$\sF_\ell^N=s_\ell c_\ell^N\ne0$.
Since $\mathcal F_v^N=0$, the operator $\mathcal F_v$ is the $\Z_N$ analog of a fermion annihilation operator.
For $N=2$, $f_v=\mathcal F_v/(2\sum_\ell|c_\ell|^2)^{1/2}$ satisfies $f_v^2=0$ and $\{f_v,f_v^\dagger\}=\I$, and the annihilation constraint is $A_vf_v=0$.

\subsection{Construction of the vertex tensor}
\label{pr:sec:vertex}

For each value $s$ of the physical index, a row vector 
$\langle w_s|=\langle s|A_v$ is a covector on the virtual legs.
We solve Eq.~\eqref{pr:local} for each row vector, requiring
$\langle w_s|\mathcal Q_v=\langle w_s|$ and
$\langle w_s|\mathcal F_v=0$.

Let $\mathcal H_q$ denote the subspace on which
$\mathcal Q_v=\omega^q$, with $q\in\Z_N$.
By the charge constraint, $\langle w_s|$ vanishes on
$\mathcal H_q$ for $q\ne0$, so only the components on
$\mathcal H_0$, of dimension $N^{n_v-1}$, remain.
Since $\mathcal Q_v\mathcal F_v=\omega^{-1}\mathcal F_v\mathcal Q_v$,
$\mathcal F_v$ maps $\mathcal H_1$ into $\mathcal H_0$, with image
$\mathcal F_v\mathcal H_1=\{\mathcal F_v|\psi\rangle:
|\psi\rangle\in\mathcal H_1\}$.
By the annihilation constraint,
$\langle w_s|\mathcal F_v|\psi\rangle=0$ for all
$|\psi\rangle\in\mathcal H_1$.
Consequently, two vectors in $\mathcal H_0$ that differ by a vector in
$\mathcal F_v\mathcal H_1$ have the same overlap with every $\langle w_s|$.
The solutions are therefore covectors on the quotient
$\mathcal H_0/\mathcal F_v\mathcal H_1$.
When $c_\ell\ne0$ and the balance condition in Eq.~\eqref{pr:balance} holds,
$\dim\,\mathcal F_v\mathcal H_1=N^{n_v-1}-N^{n_v-2}$,
as derived in the \SM.
The dimension of the solution space is therefore
\begin{equation}
 \dim\,\mathcal H_0/\mathcal F_v\mathcal H_1
 =N^{n_v-2}.
 \label{pr:quotient}
\end{equation}

We choose $\{\langle w_s|\}$ to form a basis of the solutions
and to be orthonormal, and assign each $\langle w_s|$ to a basis state
$|s\rangle$ at $v$, as in Fig.~\ref{pr:fig:protocol}(c).
The physical dimension at $v$ is then $N^{n_v-2}$, and the building block tensor is determined by
\begin{equation}
 A_v=\sum_s|s\rangle\langle w_s|,\qquad A_vA_v^\dagger=\I.
 \label{pr:solution}
\end{equation}
Note that the weights $c_\ell$ are the parameters of the construction,
subject to Eq.~\eqref{pr:balance}.
Because the weights appear in $\mathcal F_v$ in Eq.~\eqref{pr:vertexops},
the solutions and hence $A_v=A_v(\{c_\ell\})$ depend on the weights.

\subsection{Constraints on a region}
\label{pr:sec:gluing}

We now contract a finite set of vertex tensors and determine the constraints on the virtual legs along the boundary.

On each link, a leg $\ell$ of type $+$ is contracted with a leg $\ell'$ of type $-$ with the same weight $c_\ell$.
We first show that the annihilation constraint also holds after contraction.
Consider two vertices $v$ and $w$ joined by one link, with $\ell$ the last leg of $v$ and $\ell'$ the first leg of $w$.
Using Eqs.~\eqref{pr:legtypes} and \eqref{pr:local} for both $A_v$ and $A_w$, we obtain
\begin{equation}
 \prJoin{1}\quad=\quad\prJoin{0}\quad=0.
 \label{pr:gluingdiagram}
\end{equation}
Hence the annihilation constraint holds on the legs left after contraction of two vertex tensors, as does the charge constraint.
Since only the two constraints on $A_v$ and $A_w$ are used, Eq.~\eqref{pr:gluingdiagram} also holds when $A_v$ or $A_w$ is replaced by a tensor that is obtained by contracting vertex tensors and obeys the two constraints.

Let $R$ be a finite connected set of vertices, and let $A_R$ be the tensor obtained by contracting $\{A_v\}_{v\in R}$ along the links inside $R$, as depicted in Fig.~\ref{pr:fig:protocol}(d).
The virtual legs left uncontracted are the exterior legs $\ell_1,\ldots,\ell_{n_\partial}$ of $R$, ordered along the boundary of $R$.
Thus $A_R$ maps the exterior virtual legs to the physical legs in $R$.
Repeating the argument for the tensors in $R$, we obtain
\begin{align}
 \mathcal Q_R=\prod_{j=1}^{n_\partial}\sQ_{\ell_j},\qquad
 \mathcal F_R=\sum_{j=1}^{n_\partial}\omega^{\mu_j}\,\sQ_{\ell_1}\cdots\sQ_{\ell_{j-1}}\sF_{\ell_j},
 \label{pr:regionops}
\end{align}
where the integers $\mu_j$ depend on the leg orderings (Appendix~\ref{app:phases}).
The charge constraint $A_R\mathcal Q_R=A_R$ holds for any $R$. For $R$ with the topology of a disk on a planar lattice, the integers $\mu_j$ can always be chosen, independently of the weights, such that the annihilation constraint $A_R\mathcal F_R=0$ also holds.
Summing Eq.~\eqref{pr:balance} over all vertices in $R$ gives the balance condition on the exterior legs, i.e., $\mathcal F_R^N=0$, because the terms $c_\ell^N$ and $-c_\ell^N$ cancel on each link inside $R$.
By the two constraints on $A_R$, the covectors $\langle s|A_R$ satisfy the linear equations 
in Eq.~\eqref{pr:local}
with $\mathcal Q_R$ and $\mathcal F_R$ in place of $\mathcal Q_v$ and $\mathcal F_v$.
The count leading to Eq.~\eqref{pr:quotient} then applies with $n_v$ replaced by $n_\partial$, and $\operatorname{rank}A_R=N^{n_\partial-2}$.
We use the image of $A_R$ to define the parent Hamiltonian below.

\subsection{Parent Hamiltonian gap}

We now define a parent Hamiltonian for the PEPS $|\Psi\rangle$ and derive a
bound on the gap.
Let $P_R$ be the Hermitian projector onto $\operatorname{im}A_R$.
We define $H_{\rm parent}=\sum_R h_R$, with $h_R=\I-P_R$.
Each region $R$ in the sum is contractible and contains a number of sites
that does not grow with the system size, e.g., an elementary plaquette of the lattice.
Since $h_RA_R=0$, $|\Psi\rangle$ satisfies
$h_R|\Psi\rangle=0$ for all $R$, and thus is a zero-energy
ground state of $H_{\rm parent}$.

We impose periodic boundary conditions (PBC) in both directions and divide
the lattice into $H$ rows. Each row of tensors $\{ A_v\}_{v \in {\rm row}}$ winds around one direction of the torus, and we refer to the length $L$ of a row as the circumference.
Since $H_{\rm parent}$ is invariant under the translation by one row, the eigenstates of $H_{\rm parent}$ can be chosen as eigenstates of the translation with eigenvalues $e^{ik}$, where the momentum is $k=2\pi m/H$ with $m=0,\ldots,H-1$.
Contracting the tensors $A_v$ on the torus gives states with $k=0$, and we denote by $\Delta_{\rm parent}$ the lowest eigenvalue of $H_{\rm parent}$ at $k\ne0$.
Using the local constraints in Eq.~\eqref{pr:local}, we obtain, under the conditions of Appendix~\ref{app:conditions},
\begin{equation}
 \vcenter{\hbox{\prRegularCuts}}\qquad
 \boxed{\displaystyle\Delta_{\rm parent}(L,H)\le\frac{C_L}{H^2}}\,.
 \label{pr:parentgap}
\end{equation}
In the diagram, the $H$ rows of length $L$ are drawn, and the PBC are indicated by the arrows.
Here $C_L$ is finite at fixed $L$ and independent of $H$.
Thus, at fixed $L$, no gap separates the states with $k\ne0$ from the ground states as $H\to\infty$.

We construct a low-energy excited state by inserting a defect tensor 
and bound the gap by the energy expectation of the state.
At vertex $v$, we define the defect tensor $D_v=A_v\mathcal C_v$, where 
$\mathcal C_v$ is a sum of products of leg operators,
with $N$ shifts in each product:
\begin{equation}
 \prDefectInsertion
 \label{pr:deformation}
\end{equation}
For $N=2$, for instance,
\begin{equation}
 \mathcal C_v=\sum_{\ell<\ell'}
 \bigl(\sQ_1\cdots\sQ_{\ell-1}\sF_\ell\bigr)
 \bigl(\sQ_1\cdots\sQ_{\ell'-1}\sF_{\ell'}\bigr),
 \label{pr:defecttwo}
\end{equation}
which is the sum, over the pairs of legs, of the products of two summands of $\mathcal F_v$.
Insertion of the defect at $v$ gives the PEPS $|\Psi_v(D)\rangle$.
For a region $R$ on which $h_R$ acts, let $A_R\mathopen{\textup{[}}D_v\mathclose{\textup{]}}$
denote the tensor obtained by contracting $D_v$ and the tensors $A_{v'}$ with $v'\ne v$ in $R$.
We show that the sum of $A_R\mathopen{\textup{[}}D_v\mathclose{\textup{]}}$ over the vertices of $R$ equals $A_R$ with an operator $\mathcal C_R$ applied to the exterior legs.
For $N=2$ and two vertices $v$ and $w$ joined by one link, as in Eq.~\eqref{pr:gluingdiagram}, we find
\begin{equation}
 \prDefectPair{1}\,+\,\prDefectPair{2}\;=\;\prDefectPair{0}\,.
 \label{pr:defectpair}
\end{equation}
For general $R$ and $N$, with products of $N$ shifts in place of the pairs, we obtain
\[
 \prDefectSupport\,.
\]
The derivation for general $R$ and $N$ is given in the \SM.
Since the image of $A_R\mathcal C_R$ is contained in $\operatorname{im}A_R$ and $h_R=\I-P_R$, we find $h_R\sum_{v\in R}|\Psi_v(D)\rangle=0$.

We superpose the defect positions with equal amplitudes along each
row and a phase $e^{iky}$ between rows:
\begin{equation}
 |k\rangle=\sum_{y=1}^{H}e^{iky}\sum_{x=1}^{L}
 \prDefectPositions\,\,.
 \label{pr:trial}
\end{equation}
The hatched circle denotes $D_v$ at $v=(x,y)$, and all other circles
denote the original tensors $A_v$. 
Since $h_R\sum_{v\in R}|\Psi_v(D)\rangle=0$, for $h_R$ acting on rows $y$ and $y+1$ only the difference of the phase factors of the two rows contributes to $h_R|k\rangle$, and $\langle k|h_R|k\rangle$ contains the factor $|1-e^{ik}|^2$.
A lower bound on the norm squared $\langle k|k\rangle$ is derived in the \SM.
We therefore find the upper bound on the energy expectation,
\begin{equation}
 \frac{\langle k|H_{\rm parent}|k\rangle}{\langle k|k\rangle}
 \le a_L|1-e^{ik}|^2
 =4a_L\sin^2\!\frac{k}{2},
 \label{pr:rayleigh}
\end{equation}
where $a_L$ is finite and independent of $H$.
The state $|k\rangle$ in Eq.~\eqref{pr:trial} has momentum $k$.
For $k=2\pi/H$ and $H\ge2$, $4\sin^2(k/2)\le4\pi^2/H^2$, and Eq.~\eqref{pr:parentgap} follows with $C_L=4\pi^2a_L$.

\subsection{Topological degeneracy on the torus}

By the charge constraint $A_v\mathcal Q_v=A_v$ in Eq.~\eqref{pr:local},
virtual $\Z_N$ strings can be deformed through the tensors. 
On a torus, a string can wind along either of the two noncontractible paths, which gives $N^2$ possible sectors.
For each twist $g\in\Z_N$ in the boundary conditions around one direction, we take linear combinations
of states from different winding sectors to obtain a state with definite
charge $q\in\Z_N$ around the other direction, denoted by $|\Psi_{q,g}\rangle$:
\begin{equation}
 |\Psi_{q,g}\rangle=\;\vcenter{\hbox{\prSectors}}
 \label{pr:sectors}
\end{equation}
The twist is the operator $\sQ^g$ on one link of each row.
The projector $\mathcal P_q$ onto the sector with total charge $q$ on the links between two rows is represented as a matrix product operator (MPO) of bond dimension $N$, drawn as green boxes and a green dot, with
\begin{equation}
 \begin{aligned}
 i\, \prPbox\,j= \delta_{ij} \sQ^{i},\qquad
 i\,\prQbox\, j =\tfrac1N\,\delta_{ij} \omega^{-qi},
 \end{aligned}
 \label{pr:projector}
\end{equation}
where $i,j=0,\ldots,N-1$ are the bond indices and $\sQ$ acts on the leg of the box.
By the charge constraint, $\mathcal P_q$ can be moved through any row. The charge on the links between any two rows is therefore $q$, wherever $\mathcal P_q$ is inserted.

Due to the annihilation constraint, the $N^2$ states on the torus are not all independent.
Cutting one row open at the link with the twist gives a contractible region, and we denote the tensor $A_R$ and the operator $\mathcal F_R$ for a single row of $A_v$ tensors by $A_{\rm row}$ and $\mathcal F_{\rm row}$.
The annihilation constraint on the row reads
\begin{equation}
 \vcenter{\hbox{\prRowAnnihilation}}\;=A_{\rm row}\mathcal F_{\rm row}=0.
 \label{pr:rowannihilation}
\end{equation}
It follows from Eq.~\eqref{pr:rowannihilation} that $A_{\rm row}(x+\mathcal F_{\rm row}y)=A_{\rm row}x$ for vectors $x$ and $y$ on the virtual legs of $A_{\rm row}$, so that adding an element of the image of $\mathcal F_{\rm row}$ to $x$ leaves $A_{\rm row}x$ unchanged.
In $|\Psi_{q,g}\rangle$, $A_{\rm row}$ acts on vectors with $\sQ^g$ on the link with the twist and the charges $q$ and $-q$ on the legs to the rows above and below.
The vectors with $(q,g)$ and with $(g,q)$ differ, up to a factor, by an element of the image of $\mathcal F_{\rm row}$, as shown for $N=2$ in Appendix~\ref{app:exchangetwo} and for general $N$ in the \SM.
The images under $A_{\rm row}$ of the vectors with $(q,g)$ and with $(g,q)$ are therefore proportional in each row, and we obtain
\begin{equation}
 |\Psi_{q,g}\rangle=e^{i\varphi_{qg}}|\Psi_{g,q}\rangle.
 \label{pr:normkw}
\end{equation}
Here $\varphi_{qg}$ is the overall relative phase for the chosen torus.
In the \SM, we also prove that the states with $q\le g$ are linearly independent. There are $N$ diagonal choices and
$N(N-1)/2$ off-diagonal pairs, so
\begin{equation}
 \dim\operatorname{span}\{|\Psi_{q,g}\rangle:q,g\in\Z_N\}
 =\frac{N(N+1)}{2}.
 \label{pr:torusdim}
\end{equation}
The resulting degeneracy on the torus is three for $N=2$, six for $N=3$,
and ten for $N=4$.
The charge--twist exchange $(q,g)\leftrightarrow(g,q)$ is a
Kramers--Wannier-type self-duality of the states on the torus.

\subsection{Induced plaquette operators and gauge projection}
\label{pr:sec:projection}

The states constructed by the protocol can also be obtained by applying a
gauge projector to a product state. We first define the local state
$|\phi_v\rangle$ by setting all virtual indices of $A_v$ to zero:
\[
\begin{gathered}
 |\phi_v\rangle =  \begin{tikzpicture}[dia,x=1cm,y=1cm]
  \foreach \x in {-.6,-.2,.6}{
   \draw[wire,draw=black!30,line width=.9pt] (\x,0)--(\x,-.58)
    node[lab,below=3pt]{$0$};
   \fill[black] (\x,-.58) circle[radius=1.6pt];}
  \node[lab] at (.2,-.43){$\cdots$};
  \draw[ph,line width=1.2pt] (0,0)--(0,.67);
  \node[blk,minimum width=44pt,minimum height=15pt] at (0,0){$A_v$};
 \end{tikzpicture}\,\,,\quad
|\Phi\rangle=\bigotimes_v|\phi_v\rangle.
\end{gathered}
\]
To construct the gauge projector, we define an operator $O_v$ acting on vertex $v$:
\begin{equation}
 \begin{gathered}
 \begin{tikzpicture}[dia,x=1cm,y=1cm]
  \draw[ph,line width=1.2pt] (0,-.52)--(0,.52);
  \node[op,minimum width=21pt,minimum height=13pt] at (0,0){$O_v$};
  \node at (.85,0){$=$};
  \begin{scope}[xshift=3.0cm]
   \foreach \x in {-1.3,-.3,1.3}{
    \draw[wire,draw=black!30,line width=.9pt] (\x,-1.05)--(\x,1.05);}
   \node[lab] at (.5,.3){$\cdots$};
   \node[lab] at (.5,-.3){$\cdots$};
   \draw[ph,line width=1.2pt] (0,-1.55)--(0,-1.05);
   \draw[ph,line width=1.2pt] (0,1.05)--(0,1.55);
   \foreach \x/\i in {-1.3/1,-.3/2,1.3/{n_v}}{
    \node[op,minimum width=19pt,minimum height=15pt]
     at (\x,-.3){$\sZ_{\i}^{\alpha_{\i}}$};
    \node[op,minimum width=19pt,minimum height=15pt]
     at (\x,.3){$\sX_{\i}^{\beta_{\i}}$};}
   \node[blk,minimum width=90pt,minimum height=15pt] at (0,-1.05){$A_v^\dagger$};
   \node[blk,minimum width=90pt,minimum height=15pt] at (0,1.05){$A_v$};
  \end{scope}
 \end{tikzpicture}
 \end{gathered}\,\,,
 \label{pr:physicalcurrent}
\end{equation}
where the index on the virtual leg $\ell$ shifts by $\beta_\ell$, with $\sum_\ell s_\ell\beta_\ell=0$ modulo $N$, and the exponents $\alpha_\ell$ are chosen such that the product of the leg operators commutes with $\mathcal Q_v$ and $\mathcal F_v$ (Appendix~\ref{app:phases}).
It follows that $O_v$ is unitary.
By the charge constraint, $A_v$ vanishes on virtual indices $\beta_1,\ldots,\beta_{n_v}$ unless $\sum_\ell s_\ell\beta_\ell=0$ modulo $N$.
By the commutation with $\mathcal Q_v$ and $\mathcal F_v$, we find for indices with $\sum_\ell s_\ell\beta_\ell=0$
\begin{equation}
 \prLocalAction\;=\frac{1}{\sqrt N}\,O_v|\phi_v\rangle.
 \label{pr:localaction}
\end{equation}
The index $\beta$ of a link can be read as $\beta$ units of $\Z_N$ current flowing along the arrow of the link.
The charge constraint is then the conservation of the current at every vertex.
The contraction of the tensors $A_v$ is the sum over all configurations of the current, and by Eq.~\eqref{pr:localaction}, $O_v$ creates from $|\phi_v\rangle$ the state of the vertex $v$ with the current $\beta_\ell$ on the leg $\ell$.
Taking the tensor product of $O_v$ over the vertices of
an elementary plaquette $p$, with the virtual index shifting by one unit on the two legs of $v$ along $p$, gives
\begin{equation}
 W_p=\bigotimes_{v\in p}
 \begin{tikzpicture}[dia,x=1cm,y=1cm]
  \draw[ph,line width=1.2pt] (0,-.52)--(0,.52);
  \node[op,minimum width=21pt,minimum height=13pt] at (0,0){$O_v$};
 \end{tikzpicture}
 \label{pr:generalplaquette}
\end{equation}
up to a phase. The operator $W_p$ adds one unit of current around $p$ to each configuration, and we fix the phase by $W_p|\Psi\rangle=|\Psi\rangle$.
The operators $W_p$ satisfy $W_p^N=\I$ and $[W_p,W_{p'}]=0$.
The construction holds for any weights $\{c_\ell\}$
satisfying the balance condition.
All configurations of the current without winding are created from $|\Phi\rangle$ by products of the operators $W_p$, and we obtain
\begin{equation}
 |\Psi\rangle\propto P|\Phi\rangle,\qquad
 P=\prod_p \left( \I+ W_p + \cdots + W_p^{N-1}\right).
 \label{pr:projection}
\end{equation}

In addition, the states $|\Psi_{q,g}\rangle$ and $|\Psi_{q+1,g+1}\rangle$ on the torus are connected by a product of the operators $O_v$.
Taking the tensor product of $O_v$ over the vertices of a noncontractible path that crosses each row once gives
\[ \bigotimes_{v}O_v=\;\vcenter{\hbox{\prWindingPath}}\,.
\]
The tensor product adds one unit of current along the path, so that the sector changes from $(q,g)$ to $(q+1,g+1)$,
\begin{equation}
 \Bigl(\bigotimes_{v}O_v\Bigr)|\Psi_{q,g}\rangle=e^{i\varphi}|\Psi_{q+1,g+1}\rangle,
 \label{pr:winding}
\end{equation}
where $\varphi$ is a phase.
Since each $O_v$ acts on one vertex, the entanglement spectra of $|\Psi_{q,g}\rangle$ and $|\Psi_{q+1,g+1}\rangle$ coincide for any bipartition, and the entanglement spectrum therefore depends on $q$ and $g$ only through $\theta=g-q$ modulo $N$.

\section{States on the honeycomb lattice}
\label{sec:kitaev}
We now construct the states on the honeycomb lattice. Each vertex has three legs, so the physical Hilbert space at each site has dimension $N$. We label the sublattices $a$ and $b$. On $a$, we order the legs as $(z,y,x)$ with types $(+,-,+)$, and assign weights $(c_z,c_y,c_x)$ in which $c_z = 1$ is set by rescaling all weights by a common factor.
By Eq.~\eqref{pr:localaction}, the tensor on sublattice $a$ has the form
\begin{equation}
 \Atensor\;=\;A_a(k,i,j)
 =\delta_{j,k+i}X^kZ^{-i}|\phi\rangle.
 \label{kf:eq:tensor}
\end{equation}
The indices $k,i,j$ are on the $z,x,y$ bonds, respectively, and take values modulo $N$.
With Eq.~\eqref{kf:eq:tensor}, the annihilation constraint
\begin{equation}
 \begin{gathered}
 \AEdiagram\;=\;A_{a}\mathcal F_a=0,\\
 \mathcal F_{a}=\sX_z^{-1}
 -c_y\sZ_z\sX_y\sZ_y^{-1}
 +c_x\sZ_z\sZ_y^{-1}\sX_x^{-1}
 \end{gathered}
 \label{kf:eq:annihilation}
\end{equation}
reduces to a condition on the local state $|\phi\rangle$,
\begin{equation}
 (X^{-1}-\omega c_y+\omega c_xZ)|\phi\rangle=0 .
 \label{kf:eq:fermat}
\end{equation}
By the balance condition~\eqref{pr:balance}, the weights lie on the Fermat curve $c_y^N-c_x^N=1$, which is the parameter space of the protocol on the honeycomb lattice.
On sublattice $b$, the tensor is
\[
 A_b(k,i,j)=\delta_{j,k+i}Z^iX^{-k}|\phi\rangle
\]
with the same local state $|\phi\rangle$.

In what follows, we discuss the resulting states on the Fermat curve for $N=2,\ldots,5$.
In particular, 
we study the bulk properties through the norm of the state, and calculate the entanglement spectrum (ES) and entropy using the boundary theory of PEPS~\cite{Cirac2011}.

\subsection{$N=2$}

As $c_x,c_y$ vary on the Fermat curve $c_y^2-c_x^2=1$ with $c_xc_y\ne0$, the solutions $|\phi\rangle$ of Eq.~\eqref{kf:eq:fermat} range over all pure qubit states except the six eigenstates of the Pauli matrices.
We therefore label the states by the Bloch vector $\boldsymbol n=(n_x,n_y,n_z)$ of $|\phi\rangle$.
For $\boldsymbol n$ on the Bloch sphere, it follows from Eq.~\eqref{pr:projection} that the norm of the wavefunction on the plane is proportional to the partition function of the O(1) loop gas,
\begin{equation}
 \langle\Psi|\Psi\rangle\propto Z_{\rm O(1)}(\boldsymbol n)
 =\sum_{\mathcal L}\prod_{v\in\mathcal L}|n_{\gamma(v)}|
 \label{kf:eq:z2loops}
\end{equation}
Here $\mathcal L$ denotes a configuration of loops on the honeycomb lattice. The loops are closed and do not intersect, and the configuration with no loops is included in the sum. The product runs over the vertices on the loops, and $\gamma(v)$ is the type of the bond at $v$ that the loop does not occupy. 
For $n_xn_yn_z\ne0$ on the Bloch sphere, the loop gas maps to the Ising model on the triangular lattice, and by the normalization $n_x^2+n_y^2+n_z^2=1$ of the Bloch vector the Ising model is exactly at the critical point~\cite{Baxter1982}.
In particular, when $|n_{x,y,z}|=1/\sqrt3$, the state reproduces the isotropic loop gas ansatz studied in Ref.~\cite{Lee2019}.
On the other hand, $Z_{\rm O(1)}=1$ when one Bloch component vanishes.

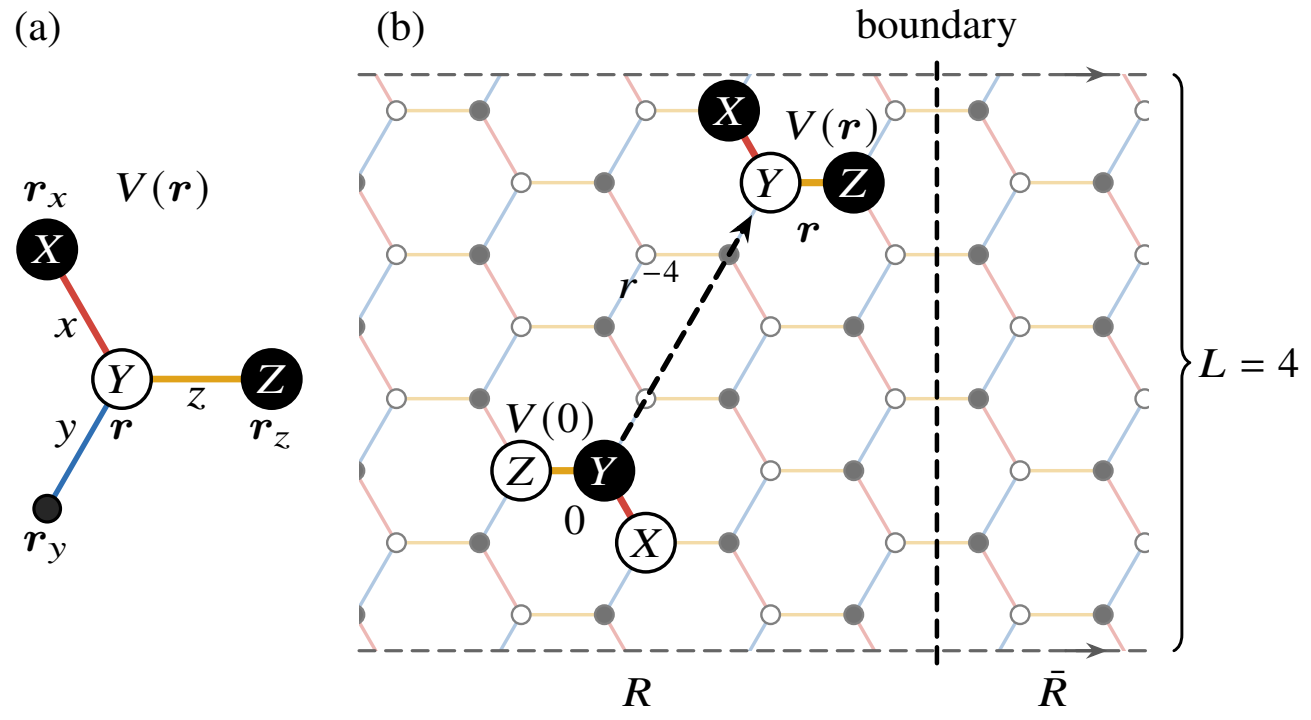
\begin{figure}[tb]
 \centering
\begin{tikzpicture}[dia,x=.55cm,y=.55cm,
  vsite/.style={circle,draw=black,line width=.65pt,minimum size=11pt,
    inner sep=0pt,font=\fontsize{8}{9}\selectfont},
  vlab/.style={font=\fontsize{8}{9}\selectfont,inner sep=1pt}]
\begin{scope}[shift={(0,3.7)}]
  \draw[xl,line width=1.25pt] (0,0)--(-.9,1.55885);
  \draw[yl,line width=1.0pt] (0,0)--(-.9,-1.55885);
  \draw[zl,line width=1.25pt] (0,0)--(1.8,0);
  \node[vlab] at (-.67,.62) {$x$};
  \node[vlab] at (-.67,-.66) {$y$};
  \node[vlab] at (.9,-.24) {$z$};
  \node[vsite,fill=white] at (0,0) {$Y$};
  \node[vsite,fill=black,text=white] at (-.9,1.55885) {$X$};
  \node[vsite,fill=black,text=white] at (1.8,0) {$Z$};
  \node[tB,minimum size=5pt] at (-.9,-1.55885) {};
  \node[vlab,anchor=south] at (-.9,1.99) {$\boldsymbol r_x$};
  \node[vlab,anchor=north] at (0,-.42) {$\boldsymbol r$};
  \node[vlab,anchor=north] at (1.8,-.42) {$\boldsymbol r_z$};
  \node[vlab,anchor=north] at (-.9,-1.76) {$\boldsymbol r_y$};
  \node[vlab] at (.5,2.27) {$V(\boldsymbol r)$};
\end{scope}
\node[font=\fontsize{8}{9}\selectfont,anchor=west] at (-1.5,7.90) {(a)};
\begin{scope}[shift={(4.3,0)}]
  \def\yb{.4330127}
  \def\yt{7.3612159}
  \begin{scope}
    \clip (-1.45,\yb) rectangle (8.05,\yt);
    \foreach \i in {-5,...,5} {\foreach \j in {-2,...,6} {
      \pgfmathsetmacro{\ax}{.5+1.5*\j}
      \pgfmathsetmacro{\ay}{.8660254+1.7320508*\i+.8660254*\j}
      \draw[xl,opacity=.38,line width=.65pt] (\ax,\ay)--++(-.5,.8660254);
      \draw[yl,opacity=.38,line width=.65pt] (\ax,\ay)--++(-.5,-.8660254);
      \draw[zl,opacity=.38,line width=.65pt] (\ax,\ay)--++(1,0);
    }}
    \foreach \i in {-5,...,5} {\foreach \j in {-2,...,6} {
      \pgfmathsetmacro{\ax}{.5+1.5*\j}
      \pgfmathsetmacro{\ay}{.8660254+1.7320508*\i+.8660254*\j}
      \node[tA,draw=black!50,line width=.45pt,minimum size=3.5pt] at (\ax,\ay) {};
      \node[tB,draw=black!50,fill=black!55,line width=.45pt,minimum size=3.5pt]
        at ({\ax-.5},{\ay-.8660254}) {};
    }}
  \end{scope}
  \draw[black!60,line width=.6pt,densely dashed] (-1.45,\yb)--(8.05,\yb);
  \draw[black!60,line width=.6pt,densely dashed] (-1.45,\yt)--(8.05,\yt);
  \foreach \yy in {\yb,\yt} {
    \draw[-{Stealth[length=4pt,width=3pt]},black!65,line width=.6pt]
      (7.05,\yy)--(7.55,\yy);
  }
  \draw[black,line width=.85pt,dash pattern=on 3pt off 2pt]
    (5.5,{\yb-.15})--(5.5,{\yt+.15});
  \node[vlab,anchor=south] at (5.5,{\yt+.25}) {boundary};
  \node[vlab,anchor=north] (halfR) at (1.9,{\yb-.25}) {$R$};
  \node[vlab,anchor=base] at (6.9,0 |- halfR.base) {$\bar R$};
  \draw[decorate,decoration={brace,amplitude=3pt},line width=.55pt]
    (8.35,\yt)--(8.35,\yb);
  \node[vlab,anchor=west] at (8.55,{(\yb+\yt)/2}) {$L=4$};
  \begin{scope}[shift={(1.5,2.5980762)}]
    \draw[xl,line width=1.35pt] (0,0)--(.5,-.8660254);
    \draw[zl,line width=1.35pt] (0,0)--(-1,0);
    \draw[xl,line width=1.35pt] (2,3.4641016)--(1.5,4.330127);
    \draw[zl,line width=1.35pt] (2,3.4641016)--(3,3.4641016);
    \draw[-{Stealth[length=5pt,width=4pt]},black,line width=1pt,
      dash pattern=on 3pt off 2pt,shorten <=7pt,shorten >=7pt]
      (0,0)--(2,3.4641016);
    \node[vsite,fill=black,text=white] at (0,0) {$Y$};
    \node[vsite,fill=white] at (.5,-.8660254) {$X$};
    \node[vsite,fill=white] at (-1,0) {$Z$};
    \node[vsite,fill=white] at (2,3.4641016) {$Y$};
    \node[vsite,fill=black,text=white] at (1.5,4.330127) {$X$};
    \node[vsite,fill=black,text=white] at (3,3.4641016) {$Z$};
    \node[vlab,anchor=north east] at (-.15,-.34) {$0$};
    \node[vlab,anchor=north west] at (2.23,3.06) {$\boldsymbol r$};
    \node[vlab] at (-.64,.60) {$V(0)$};
    \node[vlab] at (2.75,4.12) {$V(\boldsymbol r)$};
    \node[font=\fontsize{8}{9}\selectfont] at (.55,2.30) {$r^{-4}$};
  \end{scope}
  \node[font=\fontsize{8}{9}\selectfont,anchor=west] at (-1.45,7.90) {(b)};
\end{scope}
\end{tikzpicture}
\caption{(a) Sites on which
$V(\boldsymbol r)=X_{\boldsymbol r_x}Y_{\boldsymbol r}Z_{\boldsymbol r_z}$
acts. Bond labels follow Eq.~\eqref{kf:eq:tensor}.
Circles on sublattice $a$ are white, and circles on $b$ are black.
(b) Insertions of $V$ with centers $0$ on $b$ and $\boldsymbol r$ on $a$,
at $n_y=0$ and $n_x^2=n_z^2=1/2$.
On the plane, $\langle V(0)V(\boldsymbol r)\rangle_c\propto r^{-4}$
as $r\to\infty$ parallel to the $y$ bonds.
The direction changes with $n_x^2/n_z^2$.
For the cylinder ES, the top and bottom edges are identified, with $L=4$ shown.
The boundary between $R$ and $\bar R$ crosses $z$ bonds.}
\label{kf:fig:vcorr}
\end{figure}

Independently, we establish gaplessness from spin correlations, which we evaluate with a Majorana fermion representation.
We represent the Pauli operators at each site $v$ by Majorana fermions as in the solution of the Kitaev model~\cite{Kitaev2006}, e.g., $Y_v=ib^y_vc_v$.
Once the bond variables $ib^\gamma_vb^\gamma_w$ are fixed, the state of the fermions $c_v$ is Gaussian, and the correlations follow from Wick's theorem.
 We consider two operators:
$h_y(\boldsymbol r)=Y_{\boldsymbol r}Y_{\boldsymbol r_y}$ on a $y$ bond, and $V(\boldsymbol r)=X_{\boldsymbol r_x}Y_{\boldsymbol r}Z_{\boldsymbol r_z}$ [Fig.~\ref{kf:fig:vcorr}(a)], where $\boldsymbol r_\gamma$ is the nearest neighbor connected to $\boldsymbol r$ by a $\gamma$ bond. 
For the connected correlation functions of $h_y(\boldsymbol r)$ and $V(\boldsymbol r)$, we find
\begin{equation}
 \begin{aligned}
  \langle h_y(0)h_y(\boldsymbol r)\rangle_c
  &\propto r^{-6}\quad(n_xn_yn_z\ne0),\\
  \langle V(0)V(\boldsymbol r)\rangle_c
  &\propto r^{-4}\quad(n_y=0).
 \end{aligned}
 \label{kf:eq:z2corr}
\end{equation}
Here, the correlation of $V$ decays as $r^{-4}$ along one direction, which depends on $n_x^2/n_z^2$ and is parallel to the $y$ bonds at $n_x^2=n_z^2=1/2$ [Fig.~\ref{kf:fig:vcorr}(b)], and exponentially along the other directions.
Since the correlations in Eq.~\eqref{kf:eq:z2corr} decay algebraically both for $n_xn_yn_z\ne0$ and when one Bloch component vanishes, our protocol produces, for $N=2$, states that are gapless throughout the Bloch sphere except at the six Pauli eigenstates.

\begin{figure}[tb]
 \centering
 \begin{tikzpicture}
  \node[inner sep=0,anchor=north west] (sphere) at (0,0)
   {\includegraphics[width=.82\columnwidth]{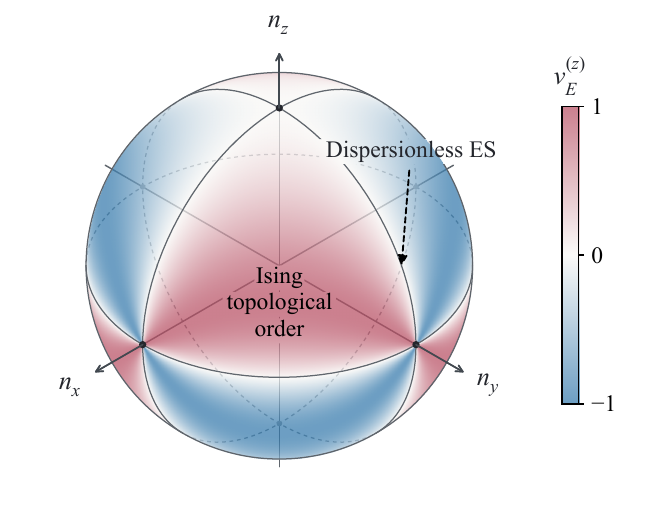}};
  \node[anchor=north east,inner sep=1pt,font=\footnotesize]
   at (sphere.north west) {(a)};
 \end{tikzpicture}\par\smallskip
 \includegraphics[width=\columnwidth]{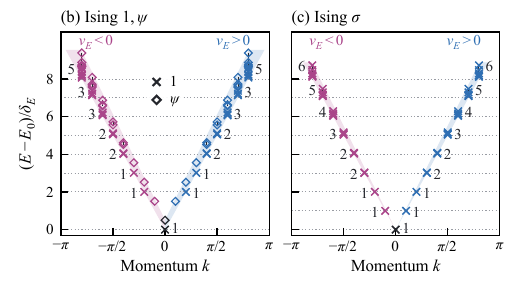}
\caption{
(a) Phase diagram on the Bloch sphere for $N=2$.
The color gives $v_E$ for a cut through $z$ bonds. The sign of $v_E$
determines the chirality of the entanglement spectrum.
The entanglement spectrum is flat on the black circles.
Away from the circles, the state has Ising topological order.
The dots denote states of the toric code.
Schmidt spectra for (b) $\theta=0$ and (c) $\theta=1$.
The degeneracies agree with the $1$ and $\psi$ towers in (b)
and the $\sigma$ tower in (c).
We take $(n_x,n_y,n_z)=(1,1,1)/\sqrt{3}$ for $v_E>0$ and
$(1,-1,1)/\sqrt{3}$ for $v_E<0$.
Momentum $k$ is measured from
the primary of each tower.}
 \label{kf:fig:z2}
\end{figure}

\begin{figure*}[t]
 \centering
 \includegraphics[width=\textwidth]{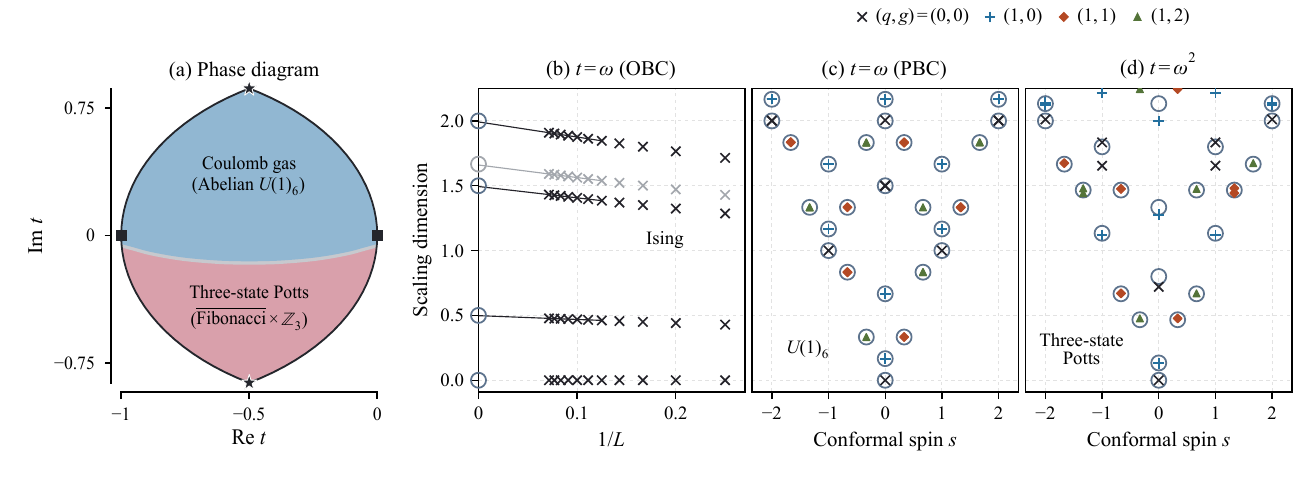}
  \caption{Phase diagram and bulk scaling dimensions for $N=3$.
 (a) Parentheses indicate the anyon content of each phase. The stars mark $t=\omega$ and $t=\omega^2$, and the squares mark $t=0$ and $t=-1$, where the state is the $\Z_3$ toric code. 
 (b) Levels of the transfer matrix on a strip of width $L=4$--$14$ under OBC. Lines are fits to $h_\infty+a/L$ for $L\ge8$. 
 (c),(d) Levels on a cylinder of circumference $L=14$ under PBC, in the sectors $(q,g)$ given in the legend.
 In (b)--(d), open circles give the CFT predictions. Crosses give the levels in (b), and the symbols in the legend give the levels in (c),(d). The scaling dimension is $h$ in (b) and $h+\bar h$ in (c),(d), where $s=h-\bar h$ is the conformal spin.}
 \label{kf:fig:z3map}
\end{figure*}

Consider a cylinder divided into two subsystems $R$ and $\bar R$ along $z$ bonds as shown in Fig.~\ref{kf:fig:vcorr}(b).
For $N=2$, the two half-cylinders can be contracted exactly.
In the sector with $\theta=g-q$ defined in  Sec.~\ref{pr:sec:projection}, where $\theta=0,1$ for $N=2$, the transfer matrix $\mathbb T_\theta$ of $\langle\Psi|\Psi\rangle$ along the cylinder satisfies the free-fermion condition~\cite{FanWu1970,Sutherland1970}, so that the dominant eigenvector of $\mathbb T_\theta$ is Gaussian.
Using the left and right dominant eigenvectors of $\mathbb T_\theta$, one can obtain the eigenvalues $p_{\vec{m}}$ of the reduced density matrix $\rho_R$, namely the Schmidt probabilities~\cite{Cirac2011}:
\begin{equation}
 p_{\vec{m}}
 =\frac1d\prod_{j=0}^{L/2-1} \frac{e^{-m_j\varepsilon_j}}{1+e^{-\varepsilon_j}},
 \qquad m_j=0,1,
 \label{kf:eq:z2prob}
\end{equation}
where $d=2^{L/2-1}$ and
\begin{equation}
 \begin{aligned}
 \varepsilon_j&=2\operatorname{arsinh}\!\left(|v_E|\tan\frac{k_j}{2}\right),\\
 k_j&=\frac{(2j+1-\theta)\pi}{L},\qquad  v_E=\frac{2n_xn_yn_z}{n_z^2+n_x^2n_y^2}.
 \end{aligned}
 \label{kf:eq:z2es}
\end{equation}
The entanglement spectrum is given by $E_{\vec{m}} = -\ln p_{\vec{0}} + \sum_j m_j\varepsilon_j$.
For $n_xn_yn_z\ne0$, the levels $E_{\vec{m}}$ at low energy form the towers of the Ising conformal field theory (CFT) with $c=1/2$~\cite{DiFrancesco1997} as $L\to\infty$.
The ES is chiral with direction determined by the sign of $v_E$, while the level spacings scale as $|v_E|/L$ because $\varepsilon(k)=|v_E|k+O(k^3)$ near $k=0$.
The sign of $v_E$ is determined by that of $n_xn_yn_z$, and the chirality reverses across each of the three circles $n_\gamma=0$ as presented in Fig.~\ref{kf:fig:z2}(a).
As shown in Fig.~\ref{kf:fig:z2}(b),(c), for $\theta=0$, $\sum_jm_j$ even and odd give the identity and energy towers of the vacuum $1$ and fermion $\psi$, respectively, whereas for $\theta=1$, $\varepsilon_0=0$ gives two copies of the spin tower of the flux $\sigma$, with conformal weight $1/16$.
The distinction between $\theta=0$ and $\theta=1$ also appears in the topological entanglement entropy: from $p_{\vec{m}}$, we find $\gamma_0=\ln2$ and $\gamma_1=\ln\sqrt2$ for both the von Neumann and R\'enyi entropies.

To establish the topology of the spin state, we return to the fermions $c_v$.
For $n_xn_yn_z\ne0$, the Chern number of the state of the fermions $c_v$ is $\nu=\operatorname{sgn}(n_xn_yn_z)$, so that a flux carries a Majorana mode~\cite{Kitaev2006}.
After the projection to spins, we obtain the fusion rules
\begin{equation}
 \sigma\times\sigma=1+\psi,\qquad
 \psi\times\sigma=\sigma,\qquad \psi\times\psi=1.
 \label{kf:eq:z2fusion}
\end{equation}
The resulting PEPS therefore has Ising topological order on the Bloch sphere except on the three circles $n_\gamma=0$, with the sign of $\nu$ equal to the sign of $v_E$ [Fig.~\ref{kf:fig:z2}(a)], while correlations in the bulk decay algebraically.
Detailed derivations and calculations for $N=2$ are provided in the \SM.

By contrast, if one Bloch component vanishes, $v_E=0$ and hence $\varepsilon_j=0$ for all $j$.
For both $\theta=0$ and $\theta=1$, all $2^{L-1}$ Schmidt probabilities are therefore $2^{1-L}$, giving a dispersionless ES with $\gamma_0=\gamma_1=\ln2$.
Note that, if $|\phi\rangle$ is one of the six Pauli eigenstates, which is outside our protocol, the PEPS reduces to the toric code.

\subsection{$N=3$}

For $N=3$, the weights lie on the Fermat curve $c_y^3-c_x^3=1$, and we label the states by $t=-c_y^3$, so that $c_x^3=-1-t$.
The rotations of the lattice by $\pm2\pi/3$ map $t$ to $-1/(1+t)$ and to $-1-1/t$, and we therefore restrict the parameter space to $0<|t|\le1$ and $0<|1+t|\le1$ (see \SM\ for more details).
Within the domain, we find two phases, the Coulomb gas phase and the three-state Potts phase, as shown in Fig.~\ref{kf:fig:z3map}(a).
The bulk is critical in both phases, whereas the universality class of the bulk, the chirality of the ES, and the anyon content differ between the two phases, as we discuss in turn below.
As representatives, we take $t=\omega$ in the Coulomb gas phase and $t=\omega^2$ in the three-state Potts phase, marked by stars in Fig.~\ref{kf:fig:z3map}(a). 

To examine the bulk, we calculate the eigenvalues of $\mathbb T_\theta$ for $\theta=0,1,2$ on a cylinder of circumference $L$, and find that
the gap of $\mathbb T_\theta$ vanishes as $1/L$ in the whole phase diagram.
From the gaps and the momenta, we therefore extract the scaling dimensions and conformal spins~\cite{Blote1986,Cardy1986}, and find agreement with a CFT in each phase.
We begin with the Coulomb gas phase, in which the CFT depends on the boundary conditions.
The dependence can be understood at $t=\omega$, where $\langle\Psi|\Psi\rangle$ reduces to a sum over configurations of loops on the honeycomb lattice, as in the case of $N=2$.
Under open boundary conditions (OBC), all loops have loop fugacity one and isotropic bond fugacity $1/\sqrt{3}$, so that $\langle\Psi|\Psi\rangle\propto Z_{\rm O(1)}(\boldsymbol n)$ with $\boldsymbol n=(1,1,1)/\sqrt3$, which is at Ising criticality with central charge $c=1/2$~\cite{Nienhuis1982}.
Consistently, as shown in Fig.~\ref{kf:fig:z3map}(b),
the spectrum of $\mathbb T_\theta$ on a strip under OBC approaches the levels of the Ising CFT as $L$ increases.
Under PBC, by contrast, a loop winding around the cylinder has loop fugacity two.
In the Coulomb gas description of the loop gas model, loop fugacity two for the loops winding around the cylinder corresponds to the absence of a background charge, which gives a compact boson with $c=1$~\cite{DiFrancesco1987,Cardy2006}.
In agreement with the Coulomb gas description, the spectrum of $\mathbb T_\theta$ presented in Fig.~\ref{kf:fig:z3map}(c) matches the $U(1)_6$ CFT that is characterized by $c=1$.
In short, $\langle\Psi|\Psi\rangle$ is described by the Coulomb gas with a background charge under OBC and without a background charge under PBC.
On the other hand, in the three-state Potts phase, the spectrum of $\mathbb T_\theta$ at $t=\omega^2$ agrees with the three-state Potts CFT with $c=4/5$, as shown in Fig.~\ref{kf:fig:z3map}(d).
The norm is thus critical in both phases, and the two phases are distinguished by the CFT of the bulk.

\begin{figure}[tb]
 \centering
 \includegraphics[width=\columnwidth]{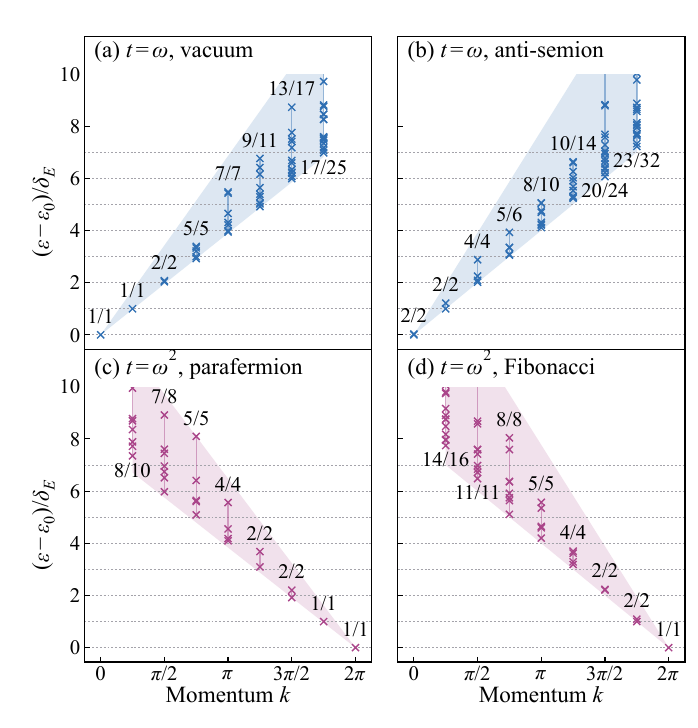}
 \caption{Entanglement spectra on a cylinder of circumference $L=16$.
 At $t=\omega$, (a) shows the vacuum and (b) the $r=3$ sector of $U(1)_6$.
 At $t=\omega^2$, (c) shows the tower of the parafermion $\psi$ and (d) the Fibonacci sector $\epsilon$.
 The sector is $\theta=0$ in (a),(c) and $\theta=1$ in (b),(d).
 Crosses give the Schmidt levels at momentum $k$ relative to the primary. We choose $\delta_E$ so the lowest level at grade one has height one in all panels. Dashed lines mark CFT grades. The two numbers at each grade give the ES and CFT multiplicities. 
 }
 \label{kf:fig:z3es}
\end{figure}

We now turn to the ES, which is chiral in both phases.
The results for the Coulomb gas phase ($t=\omega$) are presented in Fig.~\ref{kf:fig:z3es}(a),(b), in which
the lowest levels of the ES form the towers of the chiral $U(1)_6$ CFT~\cite{DiFrancesco1997}, with conformal weights $h_r=r^2/12$ for charge $r$ modulo six.
The multiplicities of the lowest levels agree with the $U(1)_6$ characters as well, and all towers disperse in one direction of the momentum, so that the ES is chiral.
The towers have charges $r=0,\pm2$ for $\theta=0$, which form the group $\Z_3$ under fusion, and $r=3,\pm1$ for $\theta=1$, which are the charges for $\theta=0$ with three added.
The sectors $\theta=0$ and $\theta=1$ are therefore distinguished by $r=3$, the anti-semion with $h_3=3/4$.
The towers of $r=0$ and $r=3$ are presented in Fig.~\ref{kf:fig:z3es}(a),(b), and the towers of $r=\pm2$ and $r=\pm1$ are not shown.
The sector $\theta=2$ is the charge conjugate of $\theta=1$ and contains the same towers as $\theta=1$.

In the three-state Potts phase, the low-lying ES instead form the towers of the $\Z_3$ parafermion CFT~\cite{Fateev1985}, the chiral part of the three-state Potts CFT.
For $\theta=0$, we find the towers of the primary fields $1$, $\psi$, and $\psi^\dagger$, whereas for $\theta=1$ we find the towers of $\epsilon,\sigma,\sigma^\dagger$.
The towers of $\psi$ and $\epsilon$ are presented in Fig.~\ref{kf:fig:z3es}(c) and (d), respectively.
Furthermore, the towers disperse in the direction opposite to the direction in the Coulomb gas phase, so that the chirality of the ES is reversed between the two phases [Fig.~\ref{kf:fig:z3es}(c),(d)].
Among the six towers, we refer to the tower of $\epsilon$, with $h_\epsilon=2/5$, as the Fibonacci sector, since $\epsilon\times\epsilon=1+\epsilon$ in the $\Z_3$ parafermion CFT [Fig.~\ref{kf:fig:z3es}(d)]. The fusion rule is obtained independently on the torus below.
Likewise, $\epsilon,\sigma,\sigma^\dagger$ for $\theta=1$ are the fusion products of $\epsilon$ with $1,\psi,\psi^\dagger$ for $\theta=0$, so that the sectors $\theta=0$ and $\theta=1$ are distinguished by $\epsilon$.
Consistently, the Fibonacci sector also appears in the entropy: at $t=\omega^2$, the difference in second R\'enyi entropy between $\theta=1$ and $\theta=0$ is $0.48$ at $L=16$, close to $\ln\varphi\approx0.481$, where $\varphi=(1+\sqrt5)/2$ is the quantum dimension of the Fibonacci anyon.

From the towers, we expect the anyon content to differ between the two phases.
To establish the anyon content, we separately calculate the modular $S$ matrix on the torus.
In the six states in Eq.~\eqref{pr:torusdim}, a $\Z_3$ factor arises from the Wilson loop operators along the two noncontractible paths of the torus, so that two sectors remain, the vacuum $1$ and a sector denoted by $b$.
Interpreting the $60^\circ$ rotation of the torus as the modular transformation $ST$~\cite{Zhang2012}, we then extract the $S$ matrix $S^{(2)}$ in the basis $(1,b)$ and the topological spin $e^{2\pi is_b}$ of $b$ (\SM).
Within one percent, $S^{(2)}$ agrees with
\begin{equation}
 \frac{1}{\sqrt2}
 \begin{pmatrix}1&1\\1&-1\end{pmatrix}
 \ \ (t=\omega),
 \qquad
 \frac{1}{\sqrt{1+\varphi^2}}
 \begin{pmatrix}1&\varphi\\\varphi&-1\end{pmatrix}
 \ \ (t=\omega^2),
 \label{kf:eq:smatrix}
\end{equation}
the $S$ matrices of the semion and Fibonacci theories, respectively.
Accordingly, from the Verlinde formula~\cite{Verlinde1988} and the rotation~\cite{Rowell2009}, we find
\begin{equation}
 \begin{aligned}
 t=\omega:&\quad b\times b=1,\quad d_b=1,\quad s_b=-1/4,\\
 t=\omega^2:&\quad b\times b=1+b,\quad d_b=\varphi,\quad s_b=-2/5,
 \end{aligned}
 \label{kf:eq:fibonacci}
\end{equation}
where $d_b$ is the quantum dimension of $b$.
Hence, at $t=\omega$, $b$ is the anti-semion, in agreement with $h_3=3/4$ in the ES, and the anyon content is $U(1)_6$.
At $t=\omega^2$, by contrast, $b$ is the Fibonacci anyon, and $d_b$ agrees with the entropy on the cylinder.
Moreover, $s_b\equiv h_3$ modulo one at $t=\omega$, whereas $s_b=-h_\epsilon$ at $t=\omega^2$. The sign relating $s_b$ to the conformal weight is reversed between the two phases, in agreement with the reversal of the chirality of the ES, and the anyon content at $t=\omega^2$ is therefore $\overline{\mathrm{Fibonacci}}\times\Z_3$.
For $N=3$, the protocol thus produces two critical phases with different anyon content.

\subsection{$N=4$ and $5$}

\begin{figure}[tb]
 \centering
 \includegraphics[width=\columnwidth]{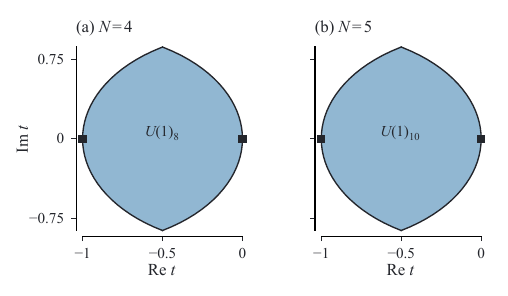}
\caption{Entanglement spectra on the Fermat curve for (a) $N=4$ and (b) $N=5$. The lowest levels of the ES agree with $U(1)_8$ in (a) and with $U(1)_{10}$ in (b) throughout the domain. Squares mark $t=0$ and $t=-1$, where the state is the $\Z_N$ toric code.}
 \label{kf:fig:z45}
\end{figure}

As for $N=3$, we label the states by $t=-c_y^N$, and the lattice symmetry restricts the parameter space to $0<|t|\le1$ and $0<|1+t|\le1$.
Unlike for $N=3$, we find for $N=4$ and $5$ a single critical phase in the whole domain [Fig.~\ref{kf:fig:z45}].
The lowest levels of the ES form the towers of the chiral $U(1)_{2N}$ CFT, with conformal weights $h_r=r^2/(4N)$, throughout the domain.

Both observations are consistent with a norm described by a boson with compactification radius $R_c$.
With $q$ as the electric charge and $g/N$ as the magnetic charge, the lowest scaling dimension in the sector $(q,g)$ of $\mathbb T_\theta$ is~\cite{DiFrancesco1987}
\begin{equation}
 x(q,g)=\frac{q^2}{2R_c^2}+\frac{R_c^2g^2}{2N^2},
 \label{kf:eq:xqg}
\end{equation}
where $|q|,|g|\le N/2$.
By Eq.~\eqref{pr:normkw}, the spectra of $\mathbb T_\theta$ in the sectors $(q,g)$ and $(g,q)$ coincide, so that $x(1,0)=x(0,1)$ and $R_c^2=N$.
At $R_c^2=N$, the conformal weights of the boson are $h=(q+g)^2/(4N)$, which are the weights $h_r$ of the towers in the ES with $r=q+g$.
The scaling dimensions obtained from the gaps of $\mathbb T_\theta$ agree with Eq.~\eqref{kf:eq:xqg} at $R_c^2=N$, with slow convergence in $L$ for $N=4$.

We therefore expect that for $N\ge4$ the bulk is described by the $U(1)_{2N}$ CFT, i.e., the boson at $R_c^2=N$, and that the ES forms the chiral part of the $U(1)_{2N}$ CFT.
The difference from $N=3$ can be understood from the operators with electric charge $\pm N$ or magnetic charge $\pm1$, which belong to the sector $(0,0)$ and have dimension $N/2$ at $R_c^2=N$.
The operators are irrelevant for $N>4$ and marginal for $N=4$, in line with the slow convergence for $N=4$.
For $N=3$, the operators are relevant, so that a phase not described by the boson is possible, as found in the three-state Potts phase.
\colorlet{sugbox}{ylink!35}
\newcommand{\suAttach}{%
\begin{tikzpicture}[dia,ph/.append style={line width=1.2pt},wire/.append style={line width=0.9pt,draw=black!30},x=1cm,y=1cm,
 lab/.append style={font=\fontsize{8}{9}\selectfont},
 blk/.append style={font=\fontsize{8}{9}\selectfont}]
 \foreach \x in {-.6,-.2,.2,.6}{\draw[wire] (\x,-.15)--(\x,-.95);}
 \draw[ph] (0,.15)--(0,.7) node[lab,right]{$s$};
 \node[blk,minimum width=44pt] at (0,0){$A_v$};
 \node at (1.3,-.1){$=$};
 \foreach \x in {2.6,3.0,3.4,3.8}{\draw[wire] (\x,-.15)--(\x,-.95);}
 \draw[mpo] (2.6,-.6)--(3.8,-.6);
 \draw[ph] (2.6,-.6)--(2.1,-.6)--(2.1,.7) node[lab,right]{$s$};
 \foreach \x in {2.6,3.0,3.4,3.8}{\node[op,fill=sugbox] at (\x,-.6){};}
 \node[lab,right] at (3.95,-.6){$\mathcal G^{\dagger}_{v,s}$};
 \node[blk,minimum width=44pt] at (3.2,0){$A_0$};
\end{tikzpicture}}
\newcommand{\suConstraint}{%
\begin{tikzpicture}[dia,ph/.append style={line width=1.2pt},wire/.append style={line width=0.9pt,draw=black!30},x=1cm,y=1cm,
 lab/.append style={font=\fontsize{8}{9}\selectfont},
 blk/.append style={font=\fontsize{8}{9}\selectfont}]
 \foreach \x in {-.6,-.2,.2,.6}{\draw[wire] (\x,-.15)--(\x,-.95);}
 \draw[ph] (0,.15)--(0,.7);
 \draw[mpo] (-.6,-.6)--(.6,-.6);
 \foreach \x in {-.6,-.2,.2,.6}{\node[op,fill=sugbox] at (\x,-.6){};}
 \foreach \x/\t in {-.6/r,-.2/u,.2/l,.6/d}{\node[lab,below] at (\x,-.95){${\rm \t}$};}
 \node[blk,minimum width=44pt] at (0,0){$A_v$};
\end{tikzpicture}}
\newcommand{\suRotation}{%
\begin{tikzpicture}[dia,ph/.append style={line width=1.2pt},wire/.append style={line width=0.9pt,draw=black!30},x=1cm,y=1cm,
 op/.append style={font=\fontsize{8}{9}\selectfont,minimum size=9.5pt,inner sep=0.7pt},
 blk/.append style={font=\fontsize{8}{9}\selectfont}]
 \foreach \x in {-.69,-.23,.23,.69}{\draw[wire] (\x,-.15)--(\x,-1.05);}
 \draw[ph] (0,.15)--(0,1.25);
 \foreach \x in {-.69,-.23,.23,.69}{\node[op] at (\x,-.6){$\sV$};}
 \node[blk,minimum width=50pt] at (0,0){$A_v$};
 \node at (1.45,0){$=$};
 \foreach \x in {2.21,2.67,3.13,3.59}{\draw[wire] (\x,-.15)--(\x,-1.05);}
 \draw[ph] (2.9,.15)--(2.9,1.25);
 \node[op,minimum width=17pt,minimum height=11pt] at (2.9,.72){$U_v$};
 \node[blk,minimum width=50pt] at (2.9,0){$A_v$};
\end{tikzpicture}}
\newcommand{\suMultiplet}{%
\begin{tikzpicture}[dia,ph/.append style={line width=1.2pt},wire/.append style={line width=0.9pt,draw=black!30},x=1cm,y=1cm,
 op/.append style={font=\fontsize{8}{9}\selectfont,minimum size=9.5pt,inner sep=0.7pt},
 lab/.append style={font=\fontsize{8}{9}\selectfont}]
 \foreach \x in {-.84,-.28,.28,.84}{\draw[wire] (\x,.55)--(\x,-1.55);}
 \draw[mpo] (-.84,-.5)--(.84,-.5);
 \draw[ph] (-.84,-.5)--(-1.4,-.5)--(-1.4,.55) node[lab,right]{$s$};
 \foreach \x in {-.84,-.28,.28,.84}{\node[op] at (\x,0){$\sV^{\dagger}$};}
 \foreach \x in {-.84,-.28,.28,.84}{\node[op,fill=sugbox,minimum size=7.5pt] at (\x,-.5){};}
 \foreach \x in {-.84,-.28,.28,.84}{\node[op] at (\x,-1){$\sV$};}
 \node at (1.67,-.5){$=$};
 \foreach \x in {3.06,3.62,4.18,4.74}{\draw[wire] (\x,.55)--(\x,-1.55);}
 \draw[mpo] (3.06,-.5)--(4.74,-.5);
 \draw[ph] (3.06,-.5)--(2.5,-.5)--(2.5,.55) node[lab,right]{$s$};
 \node[op] at (2.5,0){$U_v$};
 \foreach \x in {3.06,3.62,4.18,4.74}{\node[op,fill=sugbox,minimum size=7.5pt] at (\x,-.5){};}
\end{tikzpicture}}
\newcommand{\suRotatedConstraint}[1][sugbox]{%
\begin{tikzpicture}[dia,ph/.append style={line width=1.2pt},wire/.append style={line width=0.9pt,draw=black!30},x=1cm,y=1cm,
 op/.append style={font=\fontsize{8}{9}\selectfont,minimum size=9.5pt,inner sep=0.7pt},
 blk/.append style={font=\fontsize{8}{9}\selectfont}]
 \foreach \x in {-.69,-.23,.23,.69}{\draw[wire] (\x,-.15)--(\x,-1.5);}
 \draw[ph] (0,.15)--(0,.7);
 \draw[mpo] (-.69,-1.1)--(.69,-1.1);
 \foreach \x in {-.69,-.23,.23,.69}{\node[op] at (\x,-.6){$\sV$};}
 \foreach \x in {-.69,-.23,.23,.69}{\node[op,fill=#1,minimum size=7.5pt] at (\x,-1.1){};}
 \node[blk,minimum width=50pt] at (0,0){$A_v$};
\end{tikzpicture}}
\newcommand{\suPeps}{%
\begin{tikzpicture}[prgrid,
 op/.append style={font=\fontsize{7}{8}\selectfont,minimum size=8.5pt,inner sep=.6pt}]
 \foreach \x in {.5,1.3,2.1,2.9}{\draw[wire] (\x,0)--(\x,3.4);}
 \foreach \y in {.5,1.3,2.1,2.9}{\draw[wire] (0,\y)--(3.4,\y);}
 \foreach \y in {1.3,2.9}{\foreach \x in {.9,1.7,2.5}{\node[op] at (\x,\y){$\sQ$};}}
 \foreach \x/\y in {.5/.5,2.1/.5,1.3/1.3,2.9/1.3,.5/2.1,2.1/2.1,1.3/2.9,2.9/2.9}{\node[tA,minimum size=4.5pt] at (\x,\y){};}
 \foreach \x/\y in {1.3/.5,2.9/.5,.5/1.3,2.1/1.3,1.3/2.1,2.9/2.1,.5/2.9,2.1/2.9}{\node[tB,minimum size=4.5pt] at (\x,\y){};}
\end{tikzpicture}}
\section{Generalization to continuous symmetries}
\label{sec:su2}

In Sec.~\ref{sec:protocol}, a leg has one shift operator, and the physical dimension of a vertex is $N^{n_v-2}$.
Here we keep the $\Z_2$ charge of $N=2$ and let a leg have $m$ shift operators that anticommute with one another.
The annihilation constraints are then invariant under the group $SO(m)$, which acts on the $m$ operators as on a vector and is continuous for $m\ge2$.
As an example, we take $m=4$, for which $SO(4)$ contains the group $SU(2)$ of spin rotations, and construct states on the square lattice in Sec.~\ref{sec:su2states}.

\subsection{General construction}
\label{su2:sec:operators}

We now let a virtual leg $\ell$ have a charge operator $\sQ_\ell$ with the eigenvalues $\pm1$ and $m$ shift operators $\sF_{\ell,\alpha}$, $\alpha=1,\ldots,m$.
As in Sec.~\ref{sec:protocol}, the leg has a type $s_\ell=\pm1$ and a weight $c_\ell\in\C\setminus\{0\}$.
The operators satisfy
\begin{equation}
 \sQ_\ell \sF_{\ell,\alpha}=-\sF_{\ell,\alpha} \sQ_\ell,\qquad
 \{\sF_{\ell,\alpha},\sF_{\ell,\beta}\}=2s_\ell c_\ell^2\,\delta_{\alpha\beta}.
 \label{su2:edge}
\end{equation}
The eigenvalue $(-1)^q$ of $\sQ_\ell$ corresponds to the charge $q\in\Z_2$ on the leg, and by Eq.~\eqref{su2:edge} each $\sF_{\ell,\alpha}$ changes the charge by one.
For each $\alpha$, Eq.~\eqref{su2:edge} is a generalization of  Eq.~\eqref{pr:edge} for $N=2$ 
with anticommutation of two shift operators.
For the two legs $\ell$ and $\ell'$ of a link, of type $+$ and of type $-$, $\sQ_{\ell'}=\sQ_\ell^{T}$ and $\sF_{\ell',\alpha}=-(\sQ_\ell\sF_{\ell,\alpha})^{T}$, where $T$ denotes the transpose.

A unitary $\exp[\vartheta\,\sF_{\ell,\alpha}\sF_{\ell,\beta}/(2s_\ell c_\ell^2)]$ with $\alpha\ne\beta$ and an angle $\vartheta$ rotates $\sF_{\ell,\alpha}$ and $\sF_{\ell,\beta}$ by the angle $\vartheta$ and commutes with the other shift operators.
A product $\sV_\ell$ of the unitaries satisfies
\begin{equation}
 \sV_\ell\,\sF_{\ell,\alpha}\,\sV_\ell^{\dagger}=\sum_{\beta=1}^{m}\mathcal R_{\alpha\beta}\,\sF_{\ell,\beta},
 \label{su2:rotation}
\end{equation}
where the matrices $\mathcal R$ form the group $SO(m)$.
We refer to $\sV_\ell$ as a rotation.
Since $\sF_{\ell,\alpha}\sF_{\ell,\beta}$ commutes with $\sQ_\ell$, so does $\sV_\ell$.

At a vertex $v$ with the legs labeled $\ell=1,\ldots,n_v$ in the cyclic order, we define
\begin{equation}
 \mathcal F_{v,\alpha}=\sum_{\ell=1}^{n_v} \sQ_1\cdots\sQ_{\ell-1} \sF_{\ell,\alpha},
 \label{su2:ops}
\end{equation}
which has the form of $\mathcal F_v$ in Eq.~\eqref{pr:vertexops} for each $\alpha$.
Using Eq.~\eqref{su2:edge}, we obtain
\begin{equation}
 \{\mathcal F_{v,\alpha},\mathcal F_{v,\beta}\}=2\delta_{\alpha\beta}\sum_{\ell=1}^{n_v}s_\ell c_\ell^2 .
 \label{su2:anticommutator}
\end{equation}
We require a charge constraint and the annihilation constraints
\begin{equation}
 A_v\mathcal Q_v=\pm A_v,\qquad A_v\mathcal F_{v,\alpha}=0,\qquad \alpha=1,\ldots,m.
 \label{su2:local}
\end{equation}
In contrast to Sec.~\ref{sec:protocol}, the sign in the charge constraint is, in general, not removed by a gauge transformation.
A nontrivial solution of Eq.~\eqref{su2:local} exists only if the weights satisfy the balance condition:
\begin{equation}
 \sum_{\ell=1}^{n_v}s_\ell c_\ell^2=0.
 \label{su2:balance}
\end{equation}
Let $\mathcal V_v=\prod_\ell\sV_\ell$ be the product of rotations of the legs of $v$ with the same $\mathcal R$.
Under $\mathcal V_v$, $\mathcal F_{v,\alpha}$ transforms as $\sF_{\ell,\alpha}$ in Eq.~\eqref{su2:rotation}, $\mathcal V_v\mathcal F_{v,\alpha}\mathcal V_v^{\dagger}=\sum_\beta\mathcal R_{\alpha\beta}\mathcal F_{v,\beta}$, because $\sV_\ell$ commutes with the charge operators in Eq.~\eqref{su2:ops}.
For every solution $A_v$ of Eq.~\eqref{su2:local}, $A_v\mathcal V_v$ is therefore also a solution.

Under the balance condition, the space of solutions of the constraints has dimension $D^{n_v}/2^{m+1}$ for each sign of the charge constraint, where $D$ is the dimension of the virtual leg (Appendix~\ref{app:su2}).
The physical dimension of a tensor formed from all solutions thus grows as $D^{n_v}$ with the dimension of the leg, and it can be reduced by additional annihilation constraints with a second set of weights $\{ d_\ell \}$.
We define
\begin{equation}
 \mathcal G_{v,\alpha}=\sum_{\ell=1}^{n_v}\sQ_1\cdots\sQ_{\ell-1}\,\frac{d_\ell}{c_\ell}\,\sF_{\ell,\alpha},
 \label{su2:gops}
\end{equation}
which satisfy
\begin{equation}
 \begin{gathered}
 \{\mathcal F_{v,\alpha},\mathcal G_{v,\beta}\}=2\delta_{\alpha\beta}\sum_{\ell \in v} s_\ell c_\ell d_\ell,\\
 \{\mathcal G_{v,\alpha},\mathcal G_{v,\beta}\}=2\delta_{\alpha\beta}\sum_{\ell \in v} s_\ell d_\ell^2 .
 \end{gathered}
 \label{su2:fg}
\end{equation}
For $\{d_\ell\}$ such that the two sums in Eq.~\eqref{su2:fg} vanish, the additional constraints $ A_v \mathcal G_{v,\alpha} =0 $ reduce the number of solutions and thus the dimension of the physical leg.
Note that, for the shift operators in Sec.~\ref{sec:protocol} with $N\ge3$, the square of a shift operator is not proportional to the identity, the anticommutator of two sums with weights $c_\ell$ and $d_\ell$ is not a number, and thus a second set of weights cannot be added in the same way.

\subsection{Example: \texorpdfstring{$SU(2)$}{SU(2)}}
\label{su2:sec:leg}

For $m=4$, the group of the rotations is $SO(4)\simeq[SU(2)\times SU(2)]/\Z_2$, and the rotations of a leg are therefore generated by two spin operators, so that the constraints in Eq.~\eqref{su2:local} are invariant under spin rotations.
We consider the simplest leg that satisfies Eq.~\eqref{su2:edge}, of bond dimension four, which is the direct sum of two doublets.
For a leg of type $+$, we define the charge and shift operators as follows:
\begin{equation}
 \begin{gathered}
 \sQ_\ell=\begin{pmatrix}-\I&0\\0&\I\end{pmatrix},\qquad
 \sF_{\ell,\alpha}=c_\ell\begin{pmatrix}0&\tau_\alpha\\ \tau_\alpha^{\dagger}&0\end{pmatrix},
 \end{gathered}
 \label{su2:pauli}
\end{equation}
where $(\tau_1,\tau_2,\tau_3,\tau_4)=(\sX,\sY,\sZ,i\I)$, and the operators satisfy Eq.~\eqref{su2:edge}.
The first $2\times2$ block acts on the two states with charge $1$, and the second block on the two states with charge $0$.

Now, we define two spin operators, $\sS_\ell$ and $\mathsf J_\ell$, with the components $\alpha=1,2,3$, or $\alpha=x,y,z$,
\begin{equation}
 \sS^\alpha_\ell=\frac12\begin{pmatrix}\tau_\alpha&0\\0&0\end{pmatrix},\qquad
 \mathsf J^\alpha_\ell=\frac12\begin{pmatrix}0&0\\0&\tau_\alpha \end{pmatrix}.
 \label{su2:generators}
\end{equation}
The two states with charge $1$ have spin $1/2$ under $\sS_\ell$ and spin $0$ under $\mathsf J_\ell$, and the two states with charge $0$ have spin $0$ under $\sS_\ell$ and spin $1/2$ under $\mathsf J_\ell$, so that $\sQ_\ell=\exp(2\pi i\sS^z_\ell)$. The rotations acting on the leg $\ell$  are
\begin{equation}
 \sV_\ell=\begin{pmatrix}\sV_{\sS}&0\\0&\sV_{\mathsf J}\end{pmatrix},
 \label{su2:unitary}
\end{equation}
where $\sV_{\sS}$ and $\sV_{\mathsf J}$ are elements of $SU(2)$ generated by $\sS_\ell$ and $\mathsf J_\ell$, respectively.
Under $\sV_\ell$, the block $\tau_\alpha$ of $\sF_{\ell,\alpha}$ becomes $\sV_{\sS}\tau_\alpha\sV_{\mathsf J}^{\dagger}=\sum_\beta\mathcal R_{\alpha\beta}\tau_\beta$, where the rotation matrix $\mathcal R$ in Eq.~\eqref{su2:rotation} is fixed by $\sV_{\sS}$ and $\sV_{\mathsf J}$.
The rotations with $\sV_{\mathsf J}=\sV_{\sS}$ also form a group $SU(2)$.

\section{$SU(2)$-symmetric states on the square lattice}
\label{sec:su2states}

We now construct states on the square lattice with the charge and shift operators in Eq.~\eqref{su2:pauli} on each virtual leg.
The states are invariant under $SU(2)$, with a physical leg of spin $1/2$ or spin $1$, and have chiral ES in agreement with the $SU(2)_1$ and $SU(2)_2$ Wess--Zumino--Witten (WZW) theories~\cite{DiFrancesco1997}.

\subsection{Vertex tensors}
\label{su2:sec:tensors}

On the square lattice, we order the four legs of a vertex right, up, left, down, labeled ${\rm r},{\rm u},{\rm l},{\rm d}$, and consider two sublattices $a$ and $b$, and assign type $+$ and $-$ to the legs of $a$ and $b$, respectively.
The balance condition [Eq.~\eqref{su2:balance}] then reads $c_{\rm r}^2+c_{\rm u}^2+c_{\rm l}^2+c_{\rm d}^2=0$ on both sublattices.
Since a common factor of the weights does not change the solutions, two complex parameters remain. For simplicity, we consider weights of equal magnitude with one real parameter $\varphi$:
\begin{equation}
 \begin{aligned}
 (c_{\rm r}^2,c_{\rm u}^2,c_{\rm l}^2,c_{\rm d}^2)&=(1,e^{i\varphi},-1,-e^{i\varphi})&&\text{(sublattice $a$)},\\
 (c_{\rm r}^2,c_{\rm u}^2,c_{\rm l}^2,c_{\rm d}^2)&=(-1,-e^{i\varphi},1,e^{i\varphi})&&\text{(sublattice $b$)}.
 \end{aligned}
 \label{su2:square}
\end{equation}
With four legs, the local constraints [Eq.~\eqref{su2:local}] allow eight solutions for each sign of the charge constraint, and we take the minus sign.
As physically relevant cases, we reduce the physical leg to spin $1/2$ or spin $1$ by additional annihilation constraints, which are
\begin{equation}
 \suConstraint\;=0,
 \label{su2:additional}
\end{equation}
where the blue boxes denote the MPO of a linear combination of $\mathcal G_{v,\alpha}$ with coefficients $a_\alpha\in\C$, i.e., $\sum_\alpha a_\alpha \mathcal{G}_{v,\alpha}$.
For the second set of weights, we take $d_\ell=c_\ell^{*}$ for $\ell={\rm r},{\rm l}$ and $d_\ell=-c_\ell^{*}$ for $\ell={\rm u},{\rm d}$, which satisfy $\sum_\ell s_\ell c_\ell d_\ell=\sum_\ell s_\ell d_\ell^2=0$ with $c_\ell$ chosen in Eq.~\eqref{su2:square}.

For a physical leg of spin $1/2$, we take the rotations generated by $\sS_\ell$, with $\sV_{\mathsf J}=\I$, and define
\begin{equation}
 \begin{aligned}
 \mathcal G_{v,\uparrow}&=\mathcal G_{v,1}+i\mathcal G_{v,2},&\mathcal G_{v,\downarrow}&=-\mathcal G_{v,3}-i\mathcal G_{v,4},\\
 \widetilde{\mathcal G}_{v,\uparrow}&=\mathcal G_{v,3}-i\mathcal G_{v,4},&\widetilde{\mathcal G}_{v,\downarrow}&=\mathcal G_{v,1}-i\mathcal G_{v,2}.
 \end{aligned}
 \label{su2:doublet}
\end{equation}
Under a rotation $\mathcal V_v$ of the four legs, one can show
\begin{equation}
 \mathcal V_v\,\mathcal G_{v,\sigma}\,\mathcal V_v^{\dagger}=\sum_{\sigma'=\uparrow,\downarrow}(\sV_{\sS})_{\sigma'\sigma}\,\mathcal G_{v,\sigma'},
 \label{su2:spinor}
\end{equation}
where $\sigma=\uparrow,\downarrow$, $(\sV_{\sS})_{\sigma'\sigma}$ are the matrix elements of the block $\sV_{\sS}$ in Eq.~\eqref{su2:unitary} for a leg of type $+$, and the same equation holds for $\widetilde{\mathcal G}_{v,\sigma}$.
We then require the additional constraints
\begin{equation}
 \begin{aligned}
 A_v\mathcal G_{v,\uparrow}&=A_v\mathcal G_{v,\downarrow}=0&&\text{(sublattice $a$)},\\
 A_v\widetilde{\mathcal G}_{v,\uparrow}&=A_v\widetilde{\mathcal G}_{v,\downarrow}=0&&\text{(sublattice $b$)},
 \end{aligned}
 \label{su2:half}
\end{equation}
which allow only two of the eight solutions.
We construct $A_v$ using the two solutions.

For a physical leg of spin $1$, we take the rotations generated by $\sS_\ell+\mathsf J_\ell$, with $\sV_{\mathsf J}=\sV_{\sS}$, under which $\mathcal G_{v,4}$ is invariant, $[\mathcal G_{v,4},\mathcal V_v]=0$, and require
\begin{equation}
 A_v\mathcal G_{v,4}=0 .
 \label{su2:one}
\end{equation}
It permits only four of the eight solutions, which form a triplet and a singlet under the rotations (Appendix~\ref{app:su2}). We construct $A_v$ using the triplet.

In both cases, it follows from Eqs.~\eqref{su2:rotation} and \eqref{su2:spinor} that $A_v\mathcal V_v$ is also annihilated by both $\mathcal F_{v,\alpha}$ and $\sum_\alpha a_\alpha {\mathcal G}_{v,\alpha}$,
\begin{equation}
 \suRotatedConstraint[black!8]\;=0,\qquad\suRotatedConstraint\;=0.
 \label{su2:invariance}
\end{equation}
Consequently, the rotation of the four virtual legs is identical to a unitary on the physical leg,
\begin{equation}
 \suRotation\,,
 \label{su2:covariance}
\end{equation}
where $U_v$ is the rotation of the physical spin, a spin $1/2$ or a spin $1$ (Appendix~\ref{app:su2}).

Finally, the PEPS is obtained by the contraction of the tensors,
\begin{equation}
 |\Psi\rangle=\;\vcenter{\hbox{\suPeps}}\;,
 \label{su2:peps}
\end{equation}
where white and black circles are the tensors of sublattices $a$ and $b$, the physical legs are omitted, and the boxes are $\sQ$ on the horizontal links of alternate rows.
The operators $\sQ$ on the links are required for the annihilation constraints to hold on a finite region as well, as in Sec.~\ref{pr:sec:gluing} (Appendix~\ref{app:phases}).
On the torus, four sectors $(q,g)$ with $q,g\in\Z_2$ are defined as in Eq.~\eqref{pr:sectors}, and the charge--twist exchange in Eq.~\eqref{pr:normkw} also holds for both states (\SM).
The sectors $(1,0)$ and $(0,1)$ therefore give the same state up to a phase, and three sectors remain: $(0,0)$, $(1,0)$, and $(1,1)$.

\subsection{$S=1/2$ and $S=1$ states}
\label{su2:sec:square}

For both states, we find a single phase for $0<\varphi<\pi$, except very close to $\varphi=0$ and $\varphi=\pi$.
Neither state is therefore obtained by fine tuning of $\varphi$.
In what follows, we present and discuss results at $\varphi=90^\circ$ for spin $1/2$ and $\varphi=60^\circ$ for spin $1$.

\begin{figure}[tb]
 \centering
 \includegraphics[width=\columnwidth]{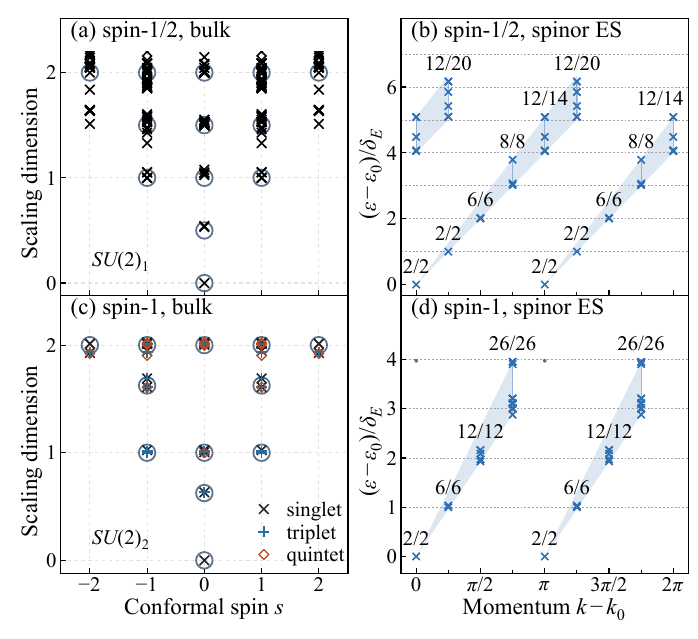}
 \caption{Bulk scaling dimensions and ES at $L=8$ for spin $1/2$ at $\varphi=90^\circ$ in (a),(b) and for spin $1$ at $\varphi=60^\circ$ in (c),(d). (a),(c) Scaling dimensions of the norm against the conformal spin $s$, at momentum $2\pi s/L$ or $2\pi s/L+\pi$. 
 Open circles give the CFT predictions, three copies of $SU(2)_1$ in (a) and five Majorana fermions in (c).
 The lowest dimension at $s=\pm1$ is set to $1$. In (c), the symbols in the legend give the multiplets under the spin rotations, the sectors are $(0,0)$ and $(1,0)$, and the spectrum up to $2$ is computed only in part. (b),(d) Two towers of the spinor primary in the ES, of $SU(2)_1$ in (b) and $SU(2)_2$ in (d), which start at the momenta $k_0$ and $k_0+\pi$. 
 }
 \label{su2:fig:half}
\end{figure}

For the spin-$1/2$ state, we find that the bulk is described by three copies of the $SU(2)_1$ CFT with central charge $3$, as seen from the scaling dimensions of the norm in Fig.~\ref{su2:fig:half}(a).
In the ES, by contrast, the lowest levels form the towers of a single $SU(2)_1$ CFT.
The multiplicities of the lowest levels agree with the $SU(2)_1$ characters as well, and all towers disperse in one direction of the momentum, so that the ES is chiral, with chiral central charge $1$.
Among the three sectors, the ES contains the tower of the vacuum in the sector $(0,0)$ and towers of the spinor primary in the sectors $(1,0)$ and $(1,1)$.
The two towers of the sector $(1,0)$ are presented in Fig.~\ref{su2:fig:half}(b).
Consistently, the difference in von Neumann entropy between the sectors $(1,0)$ and $(0,0)$ is $0.71$ at $L=8$, close to $\ln2\approx0.693$, as expected for two towers of a primary with quantum dimension $1$.

On the other hand, the bulk of the spin-$1$ state is described by the $SU(2)_2$ CFT and two more Majorana fermions, with central charge $5/2$ [Fig.~\ref{su2:fig:half}(c)].
The $SU(2)_2$ CFT is equivalent to three free Majorana fermions, which form a triplet under the spin rotations, and the other two fermions are singlets.
The ES is again chiral, and the towers and the multiplicities of the lowest levels now agree with the $SU(2)_2$ CFT, with chiral central charge $3/2$.
The towers of the three primaries belong to the three sectors: the vacuum to $(0,0)$, the primary with spin $1$ to $(1,1)$, and the spinor primary $\sigma$ to $(1,0)$ [Fig.~\ref{su2:fig:half}(d)].

\begin{figure*}[t]
 \centering
 \includegraphics[width=\textwidth]{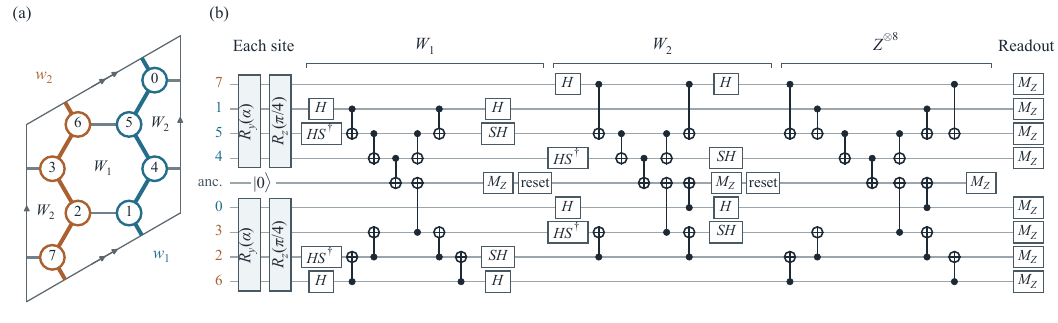}
 \caption{Winding on the eight-spin torus for $N=2$.
 (a) The eight sites on the torus, where the edges with the same number of arrows are identified. The paths of $w_1$ and $w_2$ each follow four bonds around the torus. The plaquette of $W_1$ is in the middle, and the plaquette of $W_2$ is cut into two halves by the edges with one arrow. The numbers label
 the data qubits in (b). (b) Each qubit starts in $|0\rangle$.
 The angle $\alpha$ is $\arccos(1/\sqrt{3})$ for the isotropic state
 and zero for the $Z$ control. The gates $H$ and $S=\mathrm{diag}(1,i)$
 change the measurement basis. CNOT gates transfer the parity of
 $W_1$, $W_2$, and $Z^{\otimes8}$ in turn to the same
 ancilla, where $Z^{\otimes8}$ is the product of two plaquette operators. We take the signs of the two Wilson loop operators from the final $Z$
 measurements on the eight sites. The circuit uses 31 CZ gates on the IBM Quantum processor.}
 \label{qc:z2winding}
\end{figure*}

The quantum dimension of the spinor primary $\sigma$ also appears in the entropy: the difference in second R\'enyi entropy between the sectors of $\sigma$ and of the vacuum is $1.74$ at $L=10$, close to $\ln(4\sqrt2)\approx1.733$, where $\sqrt2$ is the quantum dimension of $\sigma$ and the factor $4$ is due to the two towers and a twofold degeneracy of all levels in the sector of $\sigma$.
On tori of $L\times L$ sites, the modular $S$ matrix is obtained from the overlaps between the states that minimize the second R\'enyi entropy for cuts along the two noncontractible paths~\cite{Zhang2012}.
At $L=6$, the nine entries in the basis $(1,\psi,\sigma)$, where $1$ is the vacuum and $\psi$ the primary with spin $1$, agree within $0.004$ with
\begin{equation}
 S=\frac12\begin{pmatrix}1&1&\sqrt2\\1&1&-\sqrt2\\\sqrt2&-\sqrt2&0\end{pmatrix},
 \label{su2:smatrix}
\end{equation}
the $S$ matrix of the $SU(2)_2$ CFT.
Accordingly, from the Verlinde formula~\cite{Verlinde1988}, the fusion rules in Eq.~\eqref{kf:eq:z2fusion} hold, and the quantum dimension of $\sigma$ is $\sqrt2$, in agreement with the entropy on the cylinder.
The anyon content of the spin-$1$ state is therefore $SU(2)_2$, with a non-Abelian anyon $\sigma$ that carries spin $1/2$, as in the chiral spin liquids related to the bosonic Moore--Read state~\cite{Greiter2009,Liu2018,Chen2018,Huang2022}.

\section{Quantum preparation and winding measurement on the torus}\label{sec:circuits}

We prepare the $N=2$ honeycomb state on a torus of eight spins on the IBM Quantum processor. By measuring two Wilson loops, we distinguish the Ising sector $\sigma$ from the vacuum $1$ and the fermion $\psi$.

The preparation has two steps.
First, each site is prepared in the local state $|\phi_v\rangle$ by a rotation of the site, which gives the product state $|\Phi\rangle$.
Second, the operator $W_p$ of every plaquette is measured, and we postselect on the outcomes $W_p=1$ for all plaquettes.
The projector $P$ in Eq.~\eqref{pr:projection} is thereby applied to $|\Phi\rangle$, resulting in our target state $|\Psi\rangle$.

Since $W_p$ acts jointly on the sites of a plaquette, we measure it with an ancilla of $N$ levels, without measuring the sites individually, by the circuit
\begin{equation}
\begin{gathered}
 \begin{tikzpicture}[dia,x=.8cm,y=.72cm,lab/.append style={font=\fontsize{8}{9}\selectfont},blk/.append style={font=\fontsize{8}{9}\selectfont,minimum height=13pt}]
  \draw[ph] (0,1)--(5.1,1);
  \draw[ph,double,double distance=1.2pt] (5.65,1)--(6.45,1);
  \draw[ph] (0,0)--(6.45,0);
  \node[lab,left] at (0,1){$|0\rangle$};
  \node[lab,left] at (0,0){$|\psi\rangle$};
  \node[blk,minimum width=18pt] at (1,1){$F_N$};
  \fill (2.7,1) circle(1.5pt);
  \draw[ph] (2.7,1)--(2.7,.18);
  \node[blk,minimum width=24pt] at (2.7,0){$W_p$};
  \node[blk,minimum width=20pt] at (4.2,1){$F_N^\dagger$};
  \draw[ph,fill=white] (5.1,.76) rectangle (5.65,1.24);
  \draw[ph] (5.18,.90) arc[start angle=155,end angle=25,radius=.21];
  \draw[ph,->] (5.37,.87)--(5.51,1.13);
  \node[lab,right] at (6.45,1){$0$};
 \end{tikzpicture}
\end{gathered}
\label{qc:instrument}
\end{equation}
where $|\psi\rangle$ is the state of the sites, $F_N|j\rangle=N^{-1/2}\sum_{k=0}^{N-1}\omega^{jk}|k\rangle$ performs the discrete Fourier transform, which is the Hadamard gate for $N=2$, and the controlled-$W_p$ gate applies $W_p^j$ to the sites when the ancilla is in $|j\rangle$.
The outcome $m$ of the ancilla corresponds to the eigenvalue $\omega^m$ of $W_p$, and for the outcome $0$ the state of the sites is projected onto $W_p=1$.
On a torus, $|\Psi\rangle\propto P|\Phi\rangle$ is a superposition of sectors $(q,g)$ with different $\theta$, and $\theta$ is selected by a measurement of the Wilson loop operator, a product of powers of $Z$ along a path that winds around the torus.
The success probability of the postselection decreases exponentially with the number $n_p$ of plaquettes, approximately as $N^{-n_p}$.

The winding number has been measured in the toric code with
trapped ions~\cite{Iqbal2024Feedforward}, and loop parities have been
measured in the Kitaev honeycomb model with neutral atoms~\cite{Evered2025}.
For the torus in Fig.~\ref{qc:z2winding}(a), the product of the four plaquette operators is the identity, so three measurements suffice to impose $W_p=1$ on all four plaquettes.
We then measure $Z$ on all eight sites and
multiply the four outcomes along each of the two noncontractible paths depicted in Fig.~\ref{qc:z2winding}(a) to obtain the signs $w_1$ and $w_2$.
Each sign is the outcome of a measurement of the Wilson loop operator along the path.
Since the two paths wind around the torus in the same direction, both signs are $w_1=w_2=(-1)^\theta$ after the postselection, and an outcome with $w_1\ne w_2$ occurs only through errors.
For $n_xn_yn_z\ne0$, where the state has Ising topological order, the outcome $w_1=w_2=1$ corresponds to a linear superposition of the topological sectors of the vacuum $1$ and the fermion $\psi$, while $w_1=w_2=-1$ to the sector of the flux $\sigma$, the Ising anyon.
On the other hand, at the toric code points ($n_x=n_y=0$), the state is an eigenstate of the Wilson loop operators with eigenvalue $1$, so that only the outcome $w_1=w_2=1$ occurs in the absence of errors, and we use the toric code as a control.

\begin{figure}[tb]
 \centering
 \includegraphics[width=\columnwidth]{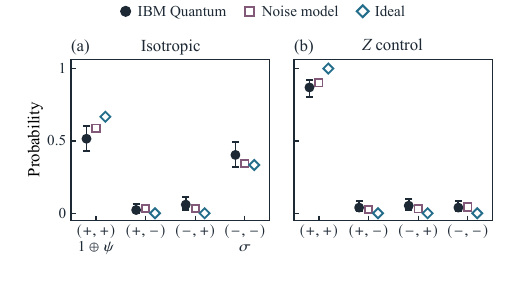}
 \caption{Winding probabilities on the IBM Quantum processor. (a) At $\boldsymbol n=(1,1,1)/\sqrt3$
 the ideal circuit gives $(-,-)$ in sector $\sigma$ and $(+,+)$ in
 sectors $1$ and $\psi$, which the measurement counts together
 as $1\oplus\psi$. (b) For the $Z$ control only $(+,+)$ occurs in
 the ideal circuit. In both panels we also show the frequencies of
 $(+,-)$ and $(-,+)$, for which the two paths disagree and the ideal
 probability is zero. Dots denote frequencies after the postselection and
 bars denote $95\%$ confidence intervals. Squares show the noise model and
 diamonds the ideal probabilities.}
 \label{qc:z2outcomes}
\end{figure}

We measure $W_p$ on the IBM Quantum processor by the circuit in Fig.~\ref{qc:z2winding}(b):
the parity of $W_p$ is transferred to the ancilla by CNOT gates.
We optimized the circuit with GPT-6.1 Astra (OpenAI), reducing the number of CZ gates, and verified by an exact simulation with ideal gates that the state after the postselection is proportional to $P|\Phi\rangle$.
We ran the circuit at $\boldsymbol n=(1,1,1)/\sqrt3$ and at the toric code point with 1024 shots each.
In the absence of errors, the probability of $w_1=w_2=-1$ after the postselection is $1/3$ at $\boldsymbol n=(1,1,1)/\sqrt3$.
We observed $w_1=w_2=-1$ in $40\%$ and $4\%$ of the shots after the postselection at $\boldsymbol n=(1,1,1)/\sqrt3$ and at the toric code point, respectively [Fig.~\ref{qc:z2outcomes}].
At $\boldsymbol n=(1,1,1)/\sqrt3$, the value $1/3$ lies within the $95\%$ confidence interval, whereas $w_1=w_2=-1$ arises at the toric code point only through errors.
An outcome with $w_1\ne w_2$ occurred in $8\%$ and $9\%$ of the shots, respectively, comparable to the $7\%$ and $6\%$ given by a noise model with the error rates of the device (\SM).

\section{Discussion}
\label{sec:discussion}

Our protocol is based on two local constraints on each tensor, conservation of a $\Z_N$ charge on the virtual legs and annihilation of the tensor by a linear combination of operators that shift the charge. Under the balance condition, which is required for a nonzero solution, the linear combination is nilpotent, a $\Z_N$ analog of a fermion annihilation operator. After contraction, both constraints hold on contractible regions, so that the tensor of each region is annihilated by a $\Z_N$ analog of a fermion annihilation operator that acts collectively on the virtual legs at the boundary,
and the rank of $A_R$ is $N^{n_\partial-2}$.
For the contractions satisfying the conditions of Appendix~\ref{app:conditions}, we prove
the bound on the gap of $H_{\rm parent}$ at fixed circumference and
the exchange of charge and twist on the torus. We derive commuting physical plaquette operators from the local tensors and express the states at fixed winding currents as gauge projections of product states. On the honeycomb lattice, translation then acts on the entanglement Hamiltonian as an exact Kramers--Wannier self-duality for any local state (\SM).

Within these constraints the local state selects the entanglement universality. For $N=2$ the cylinder ES is a chiral Ising spectrum in closed form and becomes exactly flat when a Bloch component of the local state vanishes, while correlations remain algebraic along one direction. For $N=3$ we find the Coulomb gas phase and the three-state Potts phase on the Fermat curve, with anyon content $U(1)_6$ and $\overline{\mathrm{Fibonacci}}\times\Z_3$, respectively. On the cylinder the entanglement spectra follow the $U(1)_6$ and $\Z_3$ parafermion towers, respectively, with opposite chirality. At $t=\omega^2$ the quantum dimension from the sector entropies agrees with the quantum dimension of the Fibonacci anyon obtained from the rotation of the torus. For $N=4$ and $N=5$, we find instead a single critical phase, in which the bulk is described by the $U(1)_{2N}$ CFT and the entanglement spectra by its chiral part. For the $SU(2)$-symmetric states on the square lattice, which we obtain by generalizing the protocol to continuous symmetries, we find numerically that the norm is critical and that the entanglement spectra follow the chiral $SU(2)_1$ and $SU(2)_2$ towers for spin $1/2$ and spin $1$ states, respectively. The anyon content of the state with spin $1$ is $SU(2)_2$.

Since complex conjugation reverses the momentum around the circumference of a cylinder, the entanglement spectrum of a state that is invariant under complex conjugation up to unitaries on the physical legs is invariant under the reversal of the momentum and is therefore not chiral, independently of $N$.
In all examples of Secs.~\ref{sec:kitaev} and~\ref{sec:su2states}, the entanglement spectrum is chiral whenever no such invariance holds, and we conjecture that the absence of such invariance implies a chiral entanglement spectrum in general, although a proof remains open.
An analytical account of how the variational parameters select the entanglement spectrum and the chirality beyond the closed form for $N=2$ remains open.

On the IBM Quantum processor, the signs of the Wilson loop operators associated with $\sigma$ appeared at the isotropic point with a frequency that agrees with the ideal value within the 95\% confidence interval, whereas for the $Z$ control, for which the ideal probability is zero, the signs arose only through errors.
The preparation requires no circuit that is computed classically: the variational parameters appear only in the initial state of each spin, and on the honeycomb lattice the plaquette operators that are measured are independent of the variational parameters.
The success probability of the postselection, however, decreases exponentially with the number of plaquettes.
Deterministic preparation is constrained, since sequential circuits cannot generate the tripartite entanglement that characterizes two-dimensional chiral states~\cite{Fan2025NoGo}.
States that can be prepared with finite-depth circuits and a single round of measurement and feedback are characterized by tensor symmetries~\cite{Tantivasadakarn2023,Zhang2024MF}, and whether the states of the protocol can be prepared with finite-depth circuits and feedback remains open.

\begin{acknowledgments}
H.-Y.~L. was supported by the Basic Science Research Program through the National Research Foundation (NRF) of Korea funded by the Ministry of Science and ICT (MSIT) (Grant Nos. RS-2023-00220471 and RS-2025-16064392).
\end{acknowledgments}

\section*{Data availability}
The data that support the findings of this article, including the numerical data and the data obtained on the IBM Quantum processor, are available from the authors upon reasonable request.

\section*{AI use disclosure}
Claude Fable 5.1 (Anthropic) was employed to extend the authors' proofs for $N=2$ and $N=3$ to general $N$, and to assist in developing the code for the numerical calculations under the specific direction of the authors and in proofreading and formatting the manuscript.
GPT-6.1 Astra (OpenAI) was employed to optimize the quantum circuit, as described in Sec.~\ref{sec:circuits}.
All steps and results were verified by the authors.

\appendix
\addtocontents{toc}{\string\tocdepth@munge}
\section{Charge--twist exchange for \texorpdfstring{$N=2$}{N=2}}
\label{app:exchangetwo}

We derive Eq.~\eqref{pr:normkw} for $N=2$, where the two pairs with $q\ne g$ are $(q,g)=(0,1)$ and $(1,0)$.
We apply Eq.~\eqref{pr:rowannihilation} to the tensor $A_{\rm row}$ of one row cut open at the link with the twist.
Let $\ell $ and $\ell'$ be the two ends of the link with the twist, and let $\mathcal U$ and $\mathcal D$ be the sets of virtual legs of $A_{\rm row}$ on the links to the row above and to the row below.
In the order $\ell$, $\mathcal U$, $\ell'$, $\mathcal D$ along the boundary of the row, Eq.~\eqref{pr:regionops} takes the form
\begin{equation}
 \mathcal F_{\rm row}=\omega \sF_{\ell}+\sQ_{\ell}\mathcal F_{\mathcal U}+\sQ_{\ell}\mathcal Q_{\mathcal U} \sF_{\ell'}+\sQ_{\ell}\mathcal Q_{\mathcal U}\sQ_{\ell'}\mathcal F_{\mathcal D}.
 \label{pr:fourterms}
\end{equation}
Here $\mathcal Q_{\mathcal U}$ and $\mathcal F_{\mathcal U}$ are the operators in Eq.~\eqref{pr:regionops} restricted to the legs in $\mathcal U$, and $\mathcal Q_{\mathcal D}$ and $\mathcal F_{\mathcal D}$ are defined analogously.
The argument leading to Eq.~\eqref{pr:balance} gives $\mathcal F_{\mathcal U}^N=\sum_{\ell_j\in\mathcal U}s_{\ell_j}c_{\ell_j}^N = \xi$, which we assume to be nonzero (Appendix~\ref{app:conditions}), and $\mathcal F_{\mathcal D}^N=-\xi$ by the balance condition on the row.

For the legs in $\mathcal U$, let $|q\rangle$ with $q\in\Z_2$ be vectors with charge $q$, i.e., $\mathcal Q_{\mathcal U}|q\rangle= (-1)^q|q\rangle$, such that $ \mathcal F_{\mathcal U} |q\rangle = \xi^{1-q} |q\!-\!1\rangle$.
Likewise, for the legs in $\mathcal D$, $\mathcal Q_{\mathcal D}|q\rangle=(-1)^q|q\rangle$ and $\mathcal F_{\mathcal D}|q\rangle=(-\xi)^{1-q}|q\!-\!1\rangle$.
For $(q,g) = (0,1)$, $A_{\rm row}$ acts on the vector with $\sQ$ on the link and $|0\rangle$ on $\mathcal U$ and on $\mathcal D$, drawn on the left-hand side of the equation
\begin{equation}
 \vcenter{\hbox{\prRowTerm{1}{0}{0}{n}}}\;=\;\vcenter{\hbox{\prRowTerm{0}{1}{0}{u}}}\;.
 \label{pr:exchangetwo}
\end{equation}
On the right-hand side, $\sQ$ on the link is drawn as $\sQ_\ell$ on the leg $\ell$, and $\mathcal{F}_{\mathcal U}$ is inserted on $\mathcal U$ with $|0\rangle$ replaced by $|1\rangle$.
For $(q,g)=(1,0)$, we similarly obtain
\begin{equation}
 \xi\;\vcenter{\hbox{\prRowTerm{0}{1}{1}{n}}}\;=\;\vcenter{\hbox{\prRowTerm{0}{1}{0}{d}}}\;.
 \label{pr:exchangetwob}
\end{equation}
The right-hand sides of Eqs.~\eqref{pr:exchangetwo} and \eqref{pr:exchangetwob} are the second and fourth terms in Eq.~\eqref{pr:fourterms} applied to the same vector, for which the first and third terms cancel:
\begin{equation}
 \omega\,\vcenter{\hbox{\prRowTerm{0}{1}{0}{a}}}\,+\,\vcenter{\hbox{\prRowTerm{0}{1}{0}{c}}}\,=\,0.
 \label{pr:exchangetwoc}
\end{equation}
In Eq.~\eqref{pr:exchangetwoc}, $\sQ_\ell\sF_{\ell'}$ equals $-\sF_\ell$ under the contraction of the link, as in Eq.~\eqref{pr:gluingdiagram}.
By Eq.~\eqref{pr:rowannihilation}, the right-hand sides of Eqs.~\eqref{pr:exchangetwo} and \eqref{pr:exchangetwob} therefore add up to zero, and
\begin{equation}
 \vcenter{\hbox{\prRowTerm{1}{0}{0}{n}}}\;=\;-\xi\;\vcenter{\hbox{\prRowTerm{0}{1}{1}{n}}}\;.
 \label{pr:exchangetworow}
\end{equation}
On the torus, the legs in $\mathcal U$ of each row are contracted with the legs in $\mathcal D$ of the row above.
In the contraction, the coefficient of the pair of vectors $|1\rangle$ is the coefficient of the pair of vectors $|0\rangle$ times a number of modulus $|\xi|$ (\SM).
Applied row by row, Eq.~\eqref{pr:exchangetworow} therefore gives Eq.~\eqref{pr:normkw} for $(q,g)=(0,1)$.
For $N\ge3$ the argument also applies to the pairs $(q,q+1)$ and $(q+1,q)$, and the pairs left for $N\ge4$ are treated in the \SM.

\section{Conditions on the rows and the weights}
\label{app:conditions}

Equations~\eqref{pr:parentgap} and \eqref{pr:normkw} hold under conditions on the rows of the torus and on the weights.
The conditions are stated here, and the proofs are given in the \SM.
For a set $\mathcal S$ of exterior legs of a region, let $\xi_{\mathcal S}=\sum_{\ell\in\mathcal S}s_\ell c_\ell^N$.

The conditions for Eq.~\eqref{pr:normkw} are that cutting one row open at one link gives a contractible region that contains no plaquette and that the legs $\mathcal U$ of the row on the links to the row above satisfy $\xi_{\mathcal U}\ne0$.
By the balance condition on the row, the legs $\mathcal D$ on the links to the row below then satisfy $\xi_{\mathcal D}=-\xi_{\mathcal U}$.

For Eq.~\eqref{pr:parentgap}, three conditions are added.
First, two neighboring rows are divided by cuts across the two rows into columns that contain no plaquette, and the legs $\mathcal S$ on each of the two sides of a column satisfy $\xi_{\mathcal S}\ne0$.
Second, the regions $R$ in $H_{\rm parent}$ are the regions formed by two neighboring columns.
Third, the rows repeat along the direction of $H$ with a period that is independent of $H$, and $H$ counts the periods.

On the honeycomb lattice, a row consists of $L$ $x$ bonds joined by $y$ bonds, and neighboring rows are joined by $z$ bonds, as in Fig.~\ref{kf:fig:vcorr}(b).
With the types and weights in Sec.~\ref{sec:kitaev}, $\xi_{\mathcal U}=\pm L$, and a column formed by one $x$ bond of each of two neighboring rows has $\xi_{\mathcal S}=\pm2c_y^N$ on the two sides.
The conditions therefore hold for all weights on the Fermat curve with $c_xc_y\ne0$.
The region formed by two neighboring columns contains one plaquette and two more sites, and the term $h_R$ of the region is the term of the plaquette, with the identity on the two sites (\SM).

\section{Phases on links and the condition on a plaquette}
\label{app:phases}

We derive the rule for the integers $\mu_j$ in Eq.~\eqref{pr:regionops} and the condition under which the contraction of the last link of a plaquette preserves the annihilation constraint.
On a link $e$, the operator $\sZ^{a_e}$ with $a_e\in\Z_N$ may be inserted before the contraction.
Let $\ell$ and $\ell'$ be the legs of type $+$ and $-$ on $e$.
By Eq.~\eqref{pr:legtypes}, the contraction of $\ell$ and $\ell'$ with $\sZ^{a_e}$ is invariant under $\sQ_\ell\sQ_{\ell'}$ and is annihilated by
\begin{equation}
 \sF_\ell+\omega^{a_e}\sQ_\ell\sF_{\ell'}.
 \label{pr:linkphase}
\end{equation}
When $\ell$ is the last leg of $A_v$ and $\ell'$ is the first leg of $A_w$, as in Eq.~\eqref{pr:gluingdiagram}, the annihilation constraint therefore holds after the contraction, with the shifts on the legs of $A_w$ multiplied by $\omega^{a_e}$.
When $\ell'$ precedes $\ell$, $a_e$ is replaced by $1-a_e$ because $\sQ_{\ell'}\sF_{\ell'}=\omega^{-1}\sF_{\ell'}\sQ_{\ell'}$.
For $a_e=0$ we obtain
\begin{equation}
 \prJoinRev{1}\quad=\quad\prJoinRev{0}\quad=0,
 \label{pr:joinreverse}
\end{equation}
where the arrow on the link points from the leg of type $-$ to the leg of type $+$, and a label on a gray box is the factor multiplying $\sF_\ell$ in the matrix product operator in Eq.~\eqref{pr:mpotensor}.
By the two constraints on $A_v$, moving the first leg of a vertex to the end of the leg order multiplies the shift on the leg by $\omega^{-1}$.
For three legs,
\begin{equation}
 \prOrder{1}{2}{3}{}=0\quad\Longleftrightarrow\quad
 \prOrder{2}{3}{1}{$\omega^{-1}$}=0.
 \label{pr:legmove}
\end{equation}
It follows that, along the boundary of a region $R$, $\mu_j$ increases by $a_e$ when a link $e$ is traversed from the leg of type $+$ to the leg of type $-$, by $1-a_e$ when the link is traversed in the opposite direction, and by $-1$ at a vertex where the boundary passes from the last leg to the first leg.
Let $\mu(\partial p)$ be the sum of the contributions of the links and the vertices around a plaquette $p$, in the direction opposite to the order of the legs along the boundary.
The contraction of the last link of $p$ preserves the annihilation constraint if
\begin{equation}
 \mu(\partial p)\equiv1\pmod N.
 \label{pr:closure}
\end{equation}
For the honeycomb lattice with $a_e=0$ and for the square lattice with $a_e=1$ on the horizontal links,
\begin{equation}
 \mu(\partial p)=
 \begin{tikzpicture}[dia,x=.6cm,y=.6cm,
   cl/.style={line width=1.1pt,decoration={markings,mark=at position 0.66 with {\arrow[black]{Stealth[length=4pt]}}},postaction={decorate}},
   crn/.style={draw=defect,line width=0.8pt}]
  \foreach \a/\l in {0/zl,60/yl,120/xl,180/zl,240/yl,300/xl}{\draw[\l] (\a:1)--(\a:1.42);}
  \hexagon{0}{0}
  \draw[cl,zl] (60:1)--(120:1); \draw[cl,yl] (120:1)--(180:1); \draw[cl,xl] (180:1)--(240:1);
  \draw[crn] ($(60:1)+(180:0.3)$) arc (180:300:0.3);
  \draw[crn] ($(240:1)+(0:0.3)$) arc (0:120:0.3);
  \hexsites{0}{0}
  \foreach \a/\n in {0/1,60/2,120/3,180/4,240/5,300/6}{\node[font=\tiny,inner sep=0pt] at ($(\a:1.3)+(\a+90:0.46)$){\n};}
 \end{tikzpicture}
 =3-2=1,\;\;
 \begin{tikzpicture}[dia,x=.6cm,y=.6cm,
   cl/.style={line width=0.9pt,decoration={markings,mark=at position 0.62 with {\arrow[black]{Stealth[length=4pt]}}},postaction={decorate}},
   crn/.style={draw=defect,line width=0.8pt}]
  \foreach \p/\d in {{(0,0)}/{(-0.45,0)},{(0,0)}/{(0,-0.45)},{(1.7,0)}/{(0.45,0)},{(1.7,0)}/{(0,-0.45)},
    {(1.7,1.7)}/{(0.45,0)},{(1.7,1.7)}/{(0,0.45)},{(0,1.7)}/{(-0.45,0)},{(0,1.7)}/{(0,0.45)}}{\draw[wire] \p--++\d;}
  \draw[wire] (0,0)--(1.7,0); \draw[wire] (0,1.7)--(1.7,1.7);
  \draw[cl,black!80] (0,0)--(0,1.7); \draw[cl,black!80] (1.7,1.7)--(1.7,0);
  \draw[crn] (0,1.4) arc (270:360:0.3);
  \node[op,minimum size=5pt,inner sep=0.2pt,font=\tiny] at (0.85,0){$\sZ$};
  \node[op,minimum size=5pt,inner sep=0.2pt,font=\tiny] at (0.85,1.7){$\sZ$};
  \node[tA,minimum size=4.5pt] at (0,0){}; \node[tA,minimum size=4.5pt] at (1.7,1.7){};
  \node[tB,minimum size=4.5pt] at (1.7,0){}; \node[tB,minimum size=4.5pt] at (0,1.7){};
 \end{tikzpicture}
 =2-1=1.
 \label{pr:counts}
\end{equation}
Arrows are drawn on the links that contribute $1$, and arcs at the vertices that contribute $-1$.

Integers $a_e$ that satisfy Eq.~\eqref{pr:closure} on the plaquettes of the lattice exist for all types and weights of the legs.
Let $\mu_0(\partial p)$ be $\mu(\partial p)$ for $a_e=0$ on all links, and let $\sigma_{pe}=+1$ ($-1$) when the link $e$ is traversed around $p$ from the leg of type $+$ to the leg of type $-$ (in the opposite direction).
Equation~\eqref{pr:closure} is then
\begin{equation}
 \sum_{e\in\partial p}\sigma_{pe}a_e\equiv1-\mu_0(\partial p)\pmod N.
 \label{pr:phaseeq}
\end{equation}
On a planar region, the plaquettes can be ordered such that each plaquette $p$ has a link $e_p$ that belongs to no plaquette later in the order.
With $a_e=0$ on the other links, Eq.~\eqref{pr:phaseeq} is solved from the last plaquette to the first, and the equation of $p$ determines $a_{e_p}$ for any $N$ because $\sigma_{pe_p}=\pm1$.
On the torus, where each link belongs to two plaquettes, the order exists for all plaquettes but one, and the equation of the plaquette left follows from the other equations, since $\sum_p\mu_0(\partial p)=E-V$ and $V-E+F=0$ for $V$ vertices, $E$ links, and $F$ plaquettes.

For the tensors in Sec.~\ref{sec:su2states}, the operator on a link is $\sQ$.
Because the tensors satisfy $A_v\mathcal Q_v=-A_v$, Eq.~\eqref{su2:local} holds on the exterior legs of a plaquette only if $\sQ$ is inserted on one link of the plaquette, and we insert $\sQ$ on the links in the horizontal direction in alternate rows before the contraction.
The generators on the two legs $\ell$ and $\ell'$ of a link satisfy $\sS^\alpha_{\ell'}=-(\sS^\alpha_\ell)^{T}$ and $\mathsf J^\alpha_{\ell'}=-(\mathsf J^\alpha_\ell)^{T}$ for the components $\alpha=x,y,z$ and commute with $\sQ_\ell$, so that the contraction of a link is invariant under the rotations.

In Eq.~\eqref{pr:physicalcurrent}, the exponents are
\begin{equation}
 \alpha_i=-s_i\sum_{j<i}s_j\beta_j-\delta_{s_i,-1}\beta_i,
 \label{pr:alpha}
\end{equation}
for which the product of the leg operators commutes with $\mathcal F_v$, and with $\mathcal Q_v$ when $\sum_is_i\beta_i=0$ modulo $N$.

\section{Solutions of the annihilation constraints on four legs}
\label{app:su2}

We derive the solutions of the annihilation constraints in Eq.~\eqref{su2:local} on four legs for the weights in Eq.~\eqref{su2:square}, and the tensors in Sec.~\ref{su2:sec:tensors}.

For the weights in Eq.~\eqref{su2:square}, $\sum_\ell c_\ell d_\ell=\sum_\ell c_\ell d_\ell^{*}=\sum_\ell d_\ell^2=0$ for all $v$.
Applying the argument for Eq.~\eqref{su2:anticommutator} to $\mathcal F_{v,\alpha}$, $\mathcal G_{v,\alpha}$, and the adjoints, we obtain
\begin{equation}
 \begin{gathered}
 \{\mathcal F_{v,\alpha},\mathcal G_{v,\beta}\}=\{\mathcal F_{v,\alpha},\mathcal G^{\dagger}_{v,\beta}\}=\{\mathcal G_{v,\alpha},\mathcal G_{v,\beta}\}=0,\\
 \{\mathcal F_{v,\alpha},\mathcal F^{\dagger}_{v,\beta}\}=\{\mathcal G_{v,\alpha},\mathcal G^{\dagger}_{v,\beta}\}=2\delta_{\alpha\beta}\sum_\ell|c_\ell|^2 .
 \end{gathered}
 \label{su2:galgebra}
\end{equation}
After division by $(2\sum_\ell|c_\ell|^2)^{1/2}$, the eight operators $\mathcal F_{v,\alpha}$, $\mathcal G_{v,\alpha}$ and the eight adjoints thus satisfy a canonical anticommutation algebra.
The dimension of a representation of the algebra is a multiple of $2^8$, and the space of covectors on the four legs has dimension $4^4=2^8$, so that the algebra acts irreducibly.

The eight constraints
\begin{equation}
 A_0\mathcal F_{v,\alpha}=A_0\mathcal G_{v,\alpha}=0,\qquad \alpha=1,\ldots,4,
 \label{su2:azero}
\end{equation}
therefore have one solution up to a factor, which we denote by $A_0$ with $A_0A_0^\dagger=1$, omitting the label $v$.
The solution $A_0$ is a covector on the four legs and has no physical leg.
Since Eq.~\eqref{su2:azero} is invariant under the rotations, so is $A_0$.
The covectors $A_0$ multiplied by products of the adjoints span the space of covectors, and the covectors that satisfy the annihilation constraints in Eq.~\eqref{su2:local} are the sums of products without $\mathcal F^{\dagger}_{v,\alpha}$.
The solutions of Eq.~\eqref{su2:local} are therefore spanned by
\begin{equation}
 A_0\,\mathcal G^{\dagger}_{v,\alpha_1}\cdots\mathcal G^{\dagger}_{v,\alpha_n},\qquad \alpha_1<\cdots<\alpha_n,\quad n=0,\ldots,4,
 \label{su2:products}
\end{equation}
with $1,4,6,4,1$ solutions for $n=0,\ldots,4$ and $16$ solutions in total.
Because $\sQ_\ell=\exp(2\pi i\sS^z_\ell)$ is a rotation and $A_0$ is invariant under the rotations, $A_0\mathcal Q_v=A_0$.
Since $\mathcal Q_v$ anticommutes with $\mathcal G^{\dagger}_{v,\alpha}$, a solution with $n$ operators has $\mathcal Q_v=(-1)^n$.
Under the rotations, the solutions with $n$ operators transform as the antisymmetric products of $n$ of the four operators.
With the spin $S$ of $\sum_\ell\sS_\ell$ and the spin $J$ of $\sum_\ell\mathsf J_\ell$, the representations $(S,J)$ are $(0,0)$, $(\tfrac12,\tfrac12)$, $(1,0)\oplus(0,1)$, $(\tfrac12,\tfrac12)$, and $(0,0)$ for $n=0,\ldots,4$.

A tensor with a physical leg is obtained from $A_0$ and the adjoints $\mathcal G^{\dagger}_{v,\alpha}$.
Let $\mathcal G_{v,s}$ denote sums of the four operators $\mathcal G_{v,\alpha}$ with coefficients in $\C$, labeled by $s$, and
\begin{equation}
 \begin{gathered}
 A_v=\sum_s|s\rangle\,A_0\,\mathcal G^{\dagger}_{v,s},\\[2pt]
 \suAttach
 \end{gathered}
 \label{su2:attach}
\end{equation}
where the blue boxes joined by a line are the MPO of $\mathcal G^{\dagger}_{v,s}$ in the form of Eq.~\eqref{pr:vertexops}, and the black line from the MPO is the physical index $s$.
For a multiplet of operators $\mathcal G^{\dagger}_{v,s}$ under a subgroup $SU(2)$ of the rotations,
\begin{equation}
 \suMultiplet\,,
 \label{su2:multiplet}
\end{equation}
where $\sV$ is a rotation of the subgroup on each of the four legs and $U_v$ is a unitary on the physical index $s$.
Because $A_0$ is invariant under the rotations, the rotation of the four legs of $A_v$ is then equal to $U_v$ on the physical leg [Eq.~\eqref{su2:covariance}], and the physical leg has the spin of the multiplet.

Under the rotations generated by $\sS_\ell$ alone, the block $\tau_\alpha$ of $\sF_{\ell,\alpha}$ in Eq.~\eqref{su2:pauli} becomes $\sV_{\sS}\tau_\alpha$.
With the eigenvectors $|{\uparrow}\rangle$ and $|{\downarrow}\rangle$ of $\sZ$, the blocks of the four operators in Eq.~\eqref{su2:doublet} are $\tau_1+i\tau_2=2|{\uparrow}\rangle\langle{\downarrow}|$, $-\tau_3-i\tau_4=2|{\downarrow}\rangle\langle{\downarrow}|$, $\tau_3-i\tau_4=2|{\uparrow}\rangle\langle{\uparrow}|$, and $\tau_1-i\tau_2=2|{\downarrow}\rangle\langle{\uparrow}|$, and Eq.~\eqref{su2:spinor} follows.
By Eq.~\eqref{su2:galgebra}, a product in Eq.~\eqref{su2:products} is annihilated by $\mathcal G_{v,\beta}$ if and only if $\beta$ is not among $\alpha_1,\ldots,\alpha_n$.
In the same way, $\{\mathcal G_{v,\sigma},\widetilde{\mathcal G}^{\dagger}_{v,\sigma'}\}=0$ and $\{\mathcal G_{v,\sigma},\mathcal G^{\dagger}_{v,\sigma'}\}=4\delta_{\sigma\sigma'}\sum_\ell|c_\ell|^2$, so that under the constraints with $\mathcal G_{v,\uparrow}$ and $\mathcal G_{v,\downarrow}$ the solutions are $A_0$ multiplied by products of $\widetilde{\mathcal G}^{\dagger}_{v,\uparrow}$ and $\widetilde{\mathcal G}^{\dagger}_{v,\downarrow}$.
The two solutions of Eq.~\eqref{su2:half} with $\mathcal Q_v=-1$ are therefore $A_0\widetilde{\mathcal G}^{\dagger}_{v,\uparrow}$ and $A_0\widetilde{\mathcal G}^{\dagger}_{v,\downarrow}$ on sublattice $a$, and $A_0\mathcal G^{\dagger}_{v,\uparrow}$ and $A_0\mathcal G^{\dagger}_{v,\downarrow}$ on sublattice $b$.
By Eq.~\eqref{su2:spinor}, the two solutions form a doublet with $U_v=\sV_{\sS}$ in Eq.~\eqref{su2:multiplet}, and $A_v\sum_\ell\mathsf J^z_\ell=-\tfrac12A_v$ on sublattice $a$ and $+\tfrac12A_v$ on sublattice $b$.

Under the rotations generated by $\sS_\ell+\mathsf J_\ell$, $(\sF_{\ell,1},\sF_{\ell,2},\sF_{\ell,3})$ is a vector and $\sF_{\ell,4}$ is invariant.
The tensor
\begin{equation}
 A_v=\sum_{i=1}^{3}|i\rangle\,A_0\,\mathcal G^{\dagger}_{v,i}
 \label{su2:spinone}
\end{equation}
is therefore formed from a triplet under the rotations generated by $\sum_\ell(\sS_\ell+\mathsf J_\ell)$.
Under the constraint $A_v\mathcal G_{v,4}=0$, the products in Eq.~\eqref{su2:products} without $\mathcal G^{\dagger}_{v,4}$ remain.
Among the products without $\mathcal G^{\dagger}_{v,4}$, the products with $\mathcal Q_v=-1$ are the three covectors $A_0\mathcal G^{\dagger}_{v,i}$ in Eq.~\eqref{su2:spinone} and $A_0\mathcal G^{\dagger}_{v,1}\mathcal G^{\dagger}_{v,2}\mathcal G^{\dagger}_{v,3}$, which is invariant under the rotations generated by $\sum_\ell(\sS_\ell+\mathsf J_\ell)$.

For $m$ shift operators and $n_v\ge3$ legs, the dimension $D^{n_v}/2^{m+1}$ in Sec.~\ref{su2:sec:operators} follows from Eqs.~\eqref{su2:edge} and \eqref{su2:anticommutator}.
By Eq.~\eqref{su2:edge}, $\{\mathcal F_{v,\alpha},\sF_{1,\beta}\}=2s_1c_1^2\delta_{\alpha\beta}$, so that a covector $A$ with $A\mathcal F_{v,\alpha}=0$ is $A=A\sF_{1,\alpha}\mathcal F_{v,\alpha}/(2s_1c_1^2)$, and with $\mathcal F_{v,\alpha}^2=0$ each of the $m$ annihilation constraints halves the dimension $D^{n_v}$ of the space of covectors.
A sum of the form of Eq.~\eqref{su2:gops} for one $\alpha$ with weights $x_\ell$, $\sum_\ell s_\ell c_\ell x_\ell=0$ and $\sum_\ell s_\ell x_\ell^2\ne0$, is invertible and anticommutes with $\mathcal F_{v,\beta}$ and with $\mathcal Q_v$, and multiplication by the sum thus maps the solutions with one sign of the charge constraint onto the solutions with the other sign.

\addtocontents{toc}{\string\tocdepth@restore}
\bibliography{refs}
\end{document}